\documentclass[aps,prx,twocolumn,superscriptaddress,nofootinbib,amsmath,amssymb,longbibliography]{revtex4-2}
\usepackage{amsthm}
\usepackage{newtxtext}
\usepackage{graphicx}
\usepackage{booktabs}
\usepackage{xcolor}
\usepackage{float}
\usepackage{algorithm}
\usepackage{algpseudocode}
\usepackage[colorlinks=true,linkcolor=blue!60!black,citecolor=blue!60!black, urlcolor=blue!60!black]{hyperref}
\newcommand{\Otil}{\widetilde{O}}

\newcommand{\R}{\mathbb{R}}
\newcommand{\E}{\mathbb{E}}
\renewcommand{\Pr}{\mathbb{P}}
\newcommand{\eps}{\varepsilon}

\newcommand{\Gap}{\mathrm{Gap}}
\newcommand{\ME}{\mathrm{ME}}

\newcommand{\ket}[1]{\lvert #1\rangle}
\newcommand{\bra}[1]{\langle #1\rvert}

\newtheorem{theorem}{Theorem}
\newtheorem{mainresult}{Theorem}
\newtheorem{lemma}{Lemma}

\begin{document}

\title{Approximate Nash equilibria in zero-sum games via Heisenberg-scaling quantum estimation}

\author{Antonio Sannia}
\email{asannia@usra.edu}
\thanks{These authors contributed equally.}
\affiliation{USRA Research Institute for Advanced Computer Science (RIACS), USA}

\author{Barbara Jasser}
\affiliation{Massachusetts Institute of Technology, Cambridge, MA-02139, USA}
\affiliation{Scuola Superiore Meridionale, I-80138 Napoli, Italy}
\affiliation{INFN Sezione di Napoli, via Cintia, I-80126 Napoli, Italy}

\author{Seth Lloyd}
\affiliation{Massachusetts Institute of Technology, Cambridge, MA-02139, USA}

\author{Roberto Menta}
\email{roberto.menta@sns.it}
\thanks{These authors contributed equally.}
\affiliation{Massachusetts Institute of Technology, Cambridge, MA-02139, USA}
\affiliation{NEST, Scuola Normale Superiore, I-56126 Pisa, Italy}

\begin{abstract}
Approximate Nash equilibria of zero-sum games underlie linear programming, robust optimization and adversarial learning, with equilibrium error measured by the duality gap, the sum of the players' maximal gains from unilateral deviation. By exploiting the Heisenberg scaling of quantum expectation value estimation, we give a hybrid classical-quantum algorithm that computes an $\eps$-approximate equilibrium of an $n\times m$ bounded-entry game with $\Otil((n+m)\eps^{-4/3})$ entry queries. To our knowledge, this is the first entry-query algorithm for general bounded-entry zero-sum games to improve on the $\eps^{-2}$ accuracy dependence of classical sampling in a regime where its query bound is sublinear in $nm$. We also show that any quantum entry-oracle algorithm returning classical $\eps$-approximate equilibria requires $\Omega(\sqrt{\max(n,m)\min(n,m,1/\eps)})$ entry queries in the worst case. 
\end{abstract}

\maketitle
\raggedbottom

Game theory is the mathematical language of strategic interaction, and its central solution concept is the Nash equilibrium: a choice of strategies, one per player, from which no player can improve its payoff by deviating alone~\cite{Nash50,Nash51}. The oldest and best understood case is that of two-player zero-sum games, in which one player's gain is the other's loss. Von Neumann's minimax theorem~\cite{vN28} guarantees that every such game has a value, attained by a pair of mixed strategies, and finding this equilibrium is equivalent to solving a linear program~\cite{Adler13}. Zero-sum equilibria are therefore the natural object whenever a decision must hold up against a worst case: they underlie robust optimization~\cite{BenTal09}, boosting methods that combine weak classifiers into a strong predictor~\cite{FreundSchapire99}, the adversarial training of neural networks~\cite{GAN14,Madry18} and the first programs to beat professional players at heads-up no-limit poker~\cite{DeepStack17,Libratus18}. Equilibrium algorithms have also been developed for non-interactive quantum zero-sum games, in which each player chooses a quantum state represented by a density matrix~\cite{JainWatrous09,VVMPJ25}. Here we study quantum algorithms for classical matrix games. Computing an equilibrium in a general rational two-player game is PPAD-complete~\cite{DGP09,CDT09}, whereas a rational zero-sum matrix game can be solved in polynomial time by linear programming. Here we ask how the number of matrix-entry queries grows with the action counts and the target duality-gap tolerance $\eps$, defined below. In large-scale applications the payoff matrix is too big to be read in full, and one seeks algorithms that access only a small fraction of its entries at the price of returning an approximate equilibrium.

A zero-sum game is defined by an $n\times m$ payoff matrix, $A$, whose rows and columns are indexed by the possible actions that two players can choose. The row player picks one of their $n$ possible actions and, independently, the column player selects one of their $m$ available actions. An amount $A_{ij}$ is then transferred from the row player to the column player. The row player's cost $A_{ij}$ is exactly the column player's gain, so the row player seeks to minimize it while the column player seeks to maximize it. A deterministic choice of an action is a pure strategy. An equilibrium need not exist in pure strategies, so we allow mixed strategies, i.e.\ probability distributions over the players' actions, and formulate equilibrium computation as a minimax problem.

More formally, let $x\in\Delta^n$ and $y\in\Delta^m$ be mixed strategies of the row and column player, with $\Delta^s$ denoting the probability simplex in $\R^s$. We write $\mathcal Z=\Delta^n\times\Delta^m$ for the set of strategy pairs $z=(x,y)$ and set $d=n+m$. The duality gap of the pair $(x,y)$ is
\begin{equation}\label{eq:gap}
\Gap(x,y):=\max_j(A^\top x)_j-\min_i(Ay)_i ,
\end{equation}
which corresponds to the sum of the two players' maximal gains from unilateral deviation; we also write $\Gap(z)=\Gap(x,y)$. Since the entries of $A$ are normalized to $[-1,1]$, every pair satisfies $0\le\Gap(x,y)\le2$ and, for an exact Nash equilibrium, this gap vanishes. We are interested in computing a pair of strategies that forms an $\eps$-approximate equilibrium, i.e.\ that satisfies $\Gap(x,y)\le\eps$. The query complexity of this task, i.e.\ the number of times $A$ must be accessed, is $\Otil((n+m)\eps^{-2})$ for the classical sampling algorithm of Grigoriadis and Khachiyan~\cite{GK95}. Relative to classical sampling, quantum Gibbs-sampling algorithms reduce the dimension factor from $d$ to $\sqrt d$, with entry-query bounds $\Otil(\sqrt d\,\eps^{-3})$~\cite{vAG19} and $\Otil(\sqrt d\,\eps^{-5/2})$~\cite{BGJST23}. The related bound of Gao \emph{et al.}~\cite{GJLW23} assumes operator-norm normalization $\|A\|_2\le1$, which is stronger than our entrywise normalization. Here we adopt a different strategy, which exploits the Heisenberg scaling of quantum expectation-value estimation, and obtain an entry-query bound of $\Otil((n+m)\eps^{-4/3})$. This replaces the $\eps^{-2}$ factor of the classical sampling bound by $\eps^{-4/3}$, while retaining the dimension factor $d$.

We assume standard coherent access to the binary encoding of a matrix entry via a reversible XOR oracle $O_A$. Each oracle call or classical entry read counts as one query. We exclude oracle construction and use $\Otil$ to suppress polylogarithmic factors in $d$ and $1/\eps$.

The central idea of our approach is to combine the quadratic query improvement of quantum mean estimation over independent sampling at the same additive error and failure probability with the variance-reduced classical optimization method proposed in Ref.~\cite{CJST19}. Rather than invoking a quantum routine at every optimization step, we use the proposed quantum mean-estimation procedure to compute the payoff vector $g(z):=(Ay,-A^\top x)$ at selected strategy pairs $z=(x,y)$, which we call \emph{anchors}. Its first block contains the row player's expected action costs, and its second block contains the column player's negated expected action gains. The anchor estimates are then reused across many classical updates, each requiring $O(n+m)$ entry reads and no additional quantum calls. Consequently, the whole resulting algorithm alternates between quantum estimation and classical mirror descent~\cite{beck2003mirror}, maintaining explicit probability distributions for both players throughout the computation.

More precisely, for a fixed row index \(i\), the quantum routine estimates expectations of the form \(\mu=\sum_j p_js_jA_{ij}\), where \(p\) is a probability distribution and \(s_j\in\{-1,1\}\). Applying this construction to \(A\) and its transpose covers all coordinates of \(g(z)\). We encode \(\mu\) as the probability \(a_{\mathrm{flag}}=(2+\mu)/4\) of measuring a designated flag qubit in state \(|1\rangle\), and estimate the associated Grover eigenphase using a modified phase-estimation procedure. In each run, we randomly shift the phase grid and undo the shift after measurement, following Refs.~\cite{LuLin23,vACGN23}. In the continuous-shift limit, the corrected phase error is symmetric. Folding the corrected phases maps both Grover eigenphases to the same target. We take the median of the folded estimates to suppress large errors, then convert it to an estimate of \(\mu\). This scalar mean-estimation routine, denoted \(\ME(\delta,\rho)\), controls both large errors and estimation bias. As established in Lemma~\ref{lem:E} of the Supplemental Material (SM)~\cite{SM}, for scalar additive-error tolerance \(0<\delta\leq1/4\) and per-call failure probability \(0<\rho\leq\delta^2/64\), the resulting estimator satisfies
\[
\begin{aligned}
\Pr(|\widehat\mu-\mu|>\delta)&\leq\rho,\\
|\mathbb E[\widehat\mu-\mu]|&\leq\frac{\delta^2}{8},
\end{aligned}
\]
using \(O(\delta^{-1}\log(1/\rho))\) quantum oracle queries, exhibiting Heisenberg scaling in the scalar error tolerance \(\delta\). Both guarantees hold conditionally on the history determining the estimator's inputs. The quadratic bound on conditional bias limits the accumulation of systematic error in the midpoint estimates used to update the anchor. With the same nonlinear readout and inverse-$\delta$ query scaling, standard phase estimation can incur a larger bias.
Following the iteration structure of Ref.~\cite{CJST19}, the algorithm starts from a uniform anchor $a_0$ and runs for $K$ outer iterations, which we call \emph{epochs}. In each epoch, we estimate the payoff vector at the current anchor using the quantum routine, then run $T_{\mathrm{in}}$ classical mirror-descent steps. Except in the last epoch, we make a second quantum estimate at the average of those iterates and use it to update the anchor. In epoch $k$, write $a=a_{k-1}$ for the current anchor and compute the quantum estimate
\begin{equation}
\widehat g_a=g(a)+e_k,
\label{eq:main_anchor_estimate}
\end{equation}
where $e_k$ is the anchor-estimation error. This estimate is kept fixed throughout the following inner loop.

Let $w_{k,t}=(x_{k,t},y_{k,t})$ denote the inner iterate at step $t$ of epoch $k$, and let $\Delta_{k,t}$ be a classical random estimate of the payoff change $g(w_{k,t})-g(a)$. Initially $w_{k,0}=a$, so this change vanishes and we set $\Delta_{k,0}=0$. With $\langle u,v\rangle:=\sum_{r=1}^{d}u_rv_r$ denoting the standard Euclidean inner product, we perform $T_{\mathrm{in}}$ classical entropic mirror-descent iterations,
\begin{equation}
\begin{aligned}
w_{k,t}=\arg\min_{z\in\mathcal Z}\Big\{
&\langle\widehat g_a+\Delta_{k,t-1},z\rangle\\
&+\frac{\alpha}{2}V_a(z)
+\frac{1}{\eta}V_{w_{k,t-1}}(z)
\Big\},
\end{aligned}
\label{eq:main_inner_update}
\end{equation}
where $(\alpha/2)V_a(z)$ penalizes changes from the anchor and $\eta^{-1}V_{w_{k,t-1}}(z)$ penalizes changes from the previous iterate. The parameter $\alpha$ sets the strength of the anchor penalty, and $\eta$ is the step size. For a reference pair $v=(v^x,v^y)$ with positive probabilities, the entropic Bregman divergence $V_v(z)=\mathrm{KL}(x\|v^x)+\mathrm{KL}(y\|v^y)$ adds one Kullback--Leibler divergence per player. The divergence $\mathrm{KL}(p\|q)=\sum_i p_i\ln(p_i/q_i)$ measures how much $p$ differs from $q$ and is zero exactly when they agree. Terms with $p_i=0$ are taken to be zero.

For each action, the update combines its estimated cost with its probabilities at the anchor and the previous iterate to give a weight. Dividing each player's weights by their sum gives the new distribution. Computing and normalizing one weight per action takes $O(d)$ classical operations.

We construct $\Delta_{k,t}$ using the sampling-from-the-difference method of Carmon \emph{et al.}~\cite{CJST19}: one row and one column of $A$ are sampled according to the changes in the mixed strategies relative to the anchor. Let $\mathcal F^-_{k,t}$ denote the entire history just before these fresh draws. The resulting estimator satisfies
\begin{equation}
\begin{aligned}
\mathbb E[\Delta_{k,t}\mid \mathcal F^-_{k,t}]
&=g(w_{k,t})-g(a),\\
\|\Delta_{k,t}\|_*&\leq\|w_{k,t}-a\|,
\end{aligned}
\label{eq:main_centered_correction}
\end{equation}
Here $\|\cdot\|$ and $\|\cdot\|_*$ are the primal and dual norms defined in Sec.~\ref{sm:convergence} of the SM~\cite{SM}. Each correction requires only $O(n+m)$ classical matrix-entry reads, without additional quantum calls. The classical sampling error is $\Delta_{k,t}-[g(w_{k,t})-g(a)]$. It has conditional mean zero by Eq.~\eqref{eq:main_centered_correction}. Both the correction and its conditional mean have dual norm at most $\|w_{k,t}-a\|$, so the error has dual norm at most $2\|w_{k,t}-a\|$. The anchor penalty helps control this error by discouraging large deviations from $a$.
After $T_{\mathrm{in}}$ iterations, we average the inner iterates to form the epoch midpoint $w_k=T_{\mathrm{in}}^{-1}\sum_{t=1}^{T_{\mathrm{in}}}w_{k,t}$. For $k<K$, once $w_k$ is fixed, we make new calls to $\ME(\delta,\rho)$ to estimate each coordinate of $g(w_k)$, drawing new random phase shifts and performing new quantum measurements. This gives $\widetilde g_k=g(w_k)+h_k$, where $h_k$ is the midpoint-estimation error. The next anchor is obtained through the entropic proximal update
\begin{equation}
a_k=
\arg\min_{z\in\mathcal Z}
\left\{
\langle\widetilde g_k,z\rangle
+2\alpha V_a(z)
\right\}.
\label{eq:main_outer_update}
\end{equation}
As in the inner loop, this minimization also admits an explicit solution that requires only $O(n+m)$ classical operations.

The updated anchor is used to initialize the next epoch. After $K$ epochs, the algorithm returns the average of the resulting midpoints,
\begin{equation}
\bar z=\frac{1}{K}\sum_{k=1}^K w_k.
\label{eq:main_output}
\end{equation}
The final quantum midpoint estimation and outer update are omitted, since no further epoch is required. Algorithm~\ref{alg:hybrid} summarizes the complete procedure.

\begin{algorithm}[H]
\caption{Hybrid classical--quantum algorithm for approximate Nash equilibria}
\label{alg:hybrid}
\small
\raggedright

\noindent\textbf{Input:} Entry oracle $O_A$ for $A\in[-1,1]^{n\times m}$, target duality-gap tolerance $\eps\in(0,1/2]$.\par

\noindent\textbf{Initialize:} Set parameters $\alpha$, $K$, $T_{\mathrm{in}}$, $\eta$, $\delta$, and $\rho$; set $a_0$ to uniform mixed strategies.\par

\noindent\textbf{For} $k=1,\ldots,K$:\par

\hspace*{1em}Set $a=a_{k-1}$.\par

\hspace*{1em}\textbf{Quantum:} Estimate each coordinate of $g(a)$ using $\ME(\delta,\rho)$ to obtain $\widehat g_a$.\par

\hspace*{1em}\textbf{Classical:} Set $w_{k,0}=a$ and $\Delta_{k,0}=0$.\par

\hspace*{1em}\textbf{For} $t=1,\ldots,T_{\mathrm{in}}$:\par

\hspace*{2em}Compute $w_{k,t}$ using Eq.~\eqref{eq:main_inner_update}.\par

\hspace*{2em}\textbf{If} $t<T_{\mathrm{in}}$, sample $\Delta_{k,t}$ as in Ref.~\cite{CJST19}.\par

\hspace*{1em}\textbf{End for.}\par

\hspace*{1em}Set $w_k=T_{\mathrm{in}}^{-1}\sum_{t=1}^{T_{\mathrm{in}}}w_{k,t}$.\par

\hspace*{1em}\textbf{If} $k<K$:\par

\hspace*{2em}\textbf{Quantum:} Estimate each coordinate of $g(w_k)$ using $\ME(\delta,\rho)$ to obtain $\widetilde g_k$.\par

\hspace*{2em}\textbf{Classical:} Compute $a_k$ using Eq.~\eqref{eq:main_outer_update}.\par

\hspace*{1em}\textbf{End if.}\par

\noindent\textbf{End for.}\par

\noindent\textbf{Return:} $\bar z=K^{-1}\sum_{k=1}^K w_k$.\par

\end{algorithm}

The convergence analysis must account for the error introduced by quantum anchor estimation. The error $e_k$ is reused at every inner iteration and becomes correlated with the iterates. To handle this correlation, we strengthen the variance-reduced mirror-descent analysis of Ref.~\cite{CJST19}. Suppressing the epoch index, write $e=e_k$ and $w=w_k$. The resulting inner-loop guarantee, proved as Lemma~\ref{lem:inner} in the SM, holds for any fixed anchor error $e$ and gives
\begin{equation}
\begin{aligned}
&\mathbb E\left[
\sup_{u\in\mathcal Z}
\left\{
\langle g(w)+e,w-u\rangle
-\alpha V_a(u)
\right\}
\,\middle|\,a,e
\right]\\
&\qquad\leq
-\frac{\alpha}{8}
\mathbb E\left[
\|w-a\|^2
\,\middle|\,a,e
\right].
\end{aligned}
\label{eq:main_inner_guarantee}
\end{equation}
The negative term in Eq.~\eqref{eq:main_inner_guarantee} is proportional to the expected squared distance $\mathbb E[\|w-a\|^2\mid a,e]$ between the epoch midpoint $w$ and the anchor $a$, measured in the primal norm. In the convergence proof, it cancels the corresponding positive term in the bound on the error caused by reusing the quantum anchor estimate.
The midpoint estimate is generated after the inner iterates have fixed $w_k$. Lemma~\ref{lem:E} bounds the bias of each coordinate of $h_k$ conditional on the history through the computation of $w_k$. Martingale concentration controls how the centered midpoint errors accumulate across epochs~\cite{Hoeffding1963,Azuma1967}.

Moreover, a further technical issue arises because each scalar quantum estimate has additive error at most $\delta$ only with probability at least $1-\rho$. Lemma~\ref{lem:aux} in the SM~\cite{SM} resolves this through a coupling argument: the actual algorithm is compared with an auxiliary process whose scalar estimation errors are always bounded by $\delta$. For at most $N$ scalar mean-estimation calls, the two processes disagree with probability at most $N\rho$. This allows the convergence analysis to use deterministic error bounds without conditioning on the simultaneous success of all quantum estimates.

Combining these results gives Theorem~\ref{thm:B}, stated and proved in Sec.~\ref{sm:convergence} of the SM~\cite{SM}. With the parameter choices in Eq.~\eqref{eq:T1_parameters}, for every $\eps\in(0,1/2]$ the algorithm produces a pair of mixed strategies $\bar z=(\bar x,\bar y)$ satisfying
\begin{equation}
\mathbb E[\Gap(\bar x,\bar y)]
\leq\frac{\eps}{8},
\label{eq:main_convergence}
\end{equation}
with total query complexity
\begin{equation}
\Otil\big((n+m)\eps^{-4/3}\big).
\label{eq:main_complexity}
\end{equation}
The expectation is taken over both the classical sampling and the quantum measurement randomness. 

Finally, the expected-gap guarantee can be amplified to arbitrarily high confidence. Theorem~\ref{thm:Bwrap} shows that, for any $\beta\in(0,1/2)$, independent repetitions followed by quantum verification return a candidate $\bar z_{\mathrm{out}}$. Writing $L_\beta=\ln(1/\beta)$, we have
\begin{equation}
\begin{aligned}
&\Pr\big(\Gap(\bar z_{\mathrm{out}})\leq\eps\big)
\geq 1-\beta,\\
&Q_{\mathrm{HP}}
=\Otil\left(
d\eps^{-4/3}L_\beta+d\eps^{-1}L_\beta^2
\right).
\end{aligned}
\label{eq:main_high_probability}
\end{equation}
where $Q_{\mathrm{HP}}$ is the deterministic query bound for the high-probability procedure, including repetitions and verification.
The first term bounds the cost of the independent runs. The second captures the additional dependence on $L_\beta$ from verifying the candidates. At fixed $\beta$, the bound retains the $\eps^{-4/3}$ dependence of Eq.~\eqref{eq:main_complexity}.

To complement these upper bounds, we establish a limitation on quantum algorithms for the same equilibrium-computation task. Theorem~\ref{thm:lb}, stated and proved in Sec.~\ref{sm:lb} of the SM~\cite{SM}, shows that any quantum entry-oracle algorithm which outputs classical mixed strategies with duality gap at most $\eps$, with probability at least $2/3$ on every input, requires
\begin{equation}
Q=\Omega\!\left(
\sqrt{
\max\{n,m\}\,
\min\left\{n,m,\frac1\eps\right\}
}
\right)
\label{eq:main_lower_bound}
\end{equation}
queries in the worst case, for $n,m\ge2$ and $0<\eps\le1/8$. The bound holds for matrices with entries in $\{\pm1\}$. At constant accuracy and for square games, it matches the dimension exponent of the $\Omega(\sqrt n)$ lower bound of Li \emph{et al.}~\cite[Theorem~10]{LCW19}.

The upper bound in Eq.~\eqref{eq:main_complexity} improves on classical sampling's $\eps^{-2}$ inverse-gap dependence while retaining explicit mixed strategies. The key is to control both the conditional bias of the estimator and the correlations created by reusing its outputs. The $O(\delta^2)$ conditional-bias bound permits a scalar estimation tolerance $\delta=\Theta(\eps^{2/3})$ while meeting the target duality gap $\eps$. The negative term in Eq.~\eqref{eq:main_inner_guarantee} helps control the effect of reusing the anchor estimate across the classical inner iterations. Together, these properties yield the $\eps^{-4/3}$ query dependence without requiring a quantum representation of the final strategies.

Table~\ref{tab:sota} summarizes the tradeoff between dimension $d=n+m$ and inverse duality-gap tolerance $1/\eps$. Before applying the full-matrix query cap, our bound has a smaller inverse-gap exponent than classical sampling and a larger dimension exponent than quantum Gibbs sampling. For balanced games, $n\asymp m$, our $d\eps^{-4/3}$ entry-query bound is no larger, up to logarithmic factors, than either the $nm$ reads needed to load the full matrix or the $\sqrt d\,\eps^{-5/2}$ bound of Ref.~\cite{BGJST23}, in the regime
\begin{equation}
\eps^{-4/3}\lesssim d\lesssim\eps^{-7/3}.
\end{equation}
These comparisons concern entry-query counts at the same target gap $\eps$ and fixed constant success probability. The extra $\Otil(\eps^{-3})$ time term in Ref.~\cite{BGJST23} comes from computing a polynomial transform and requires no entry queries. In the exact matrix--vector product model, the corresponding upper bound is $\Otil(\eps^{-2/3})$ matvecs~\cite{KOS26}, with accuracy-dependent lower bounds in that model~\cite{KS25,WF26}. Quantum mirror descent with preloaded quantum read-only memory also uses a different input-access model~\cite{KimEtAl25}. The running time of our algorithm depends on the implementation of the entry oracle and coherent access to the strategy distributions, as discussed in Sec.~\ref{sm:convergence} of the SM~\cite{SM}.

\begin{table}[H]
\centering
\caption{Entry-query bounds at gap $\eps$ and constant success probability for $|A_{ij}|\le1$, up to logarithms and constant factors. Reading all $nm$ entries and solving a linear program gives a separate query cap. All outputs are classical. Empirical outputs list sampled actions, and dense outputs list all probabilities.}\label{tab:sota}
\begin{ruledtabular}
\begin{tabular}{lll}
Method & Queries & Output\\
\colrule
Classical sampling~\cite{GK95} & $d\eps^{-2}$ & empirical\\
Quantum Gibbs sampling~\cite{vAG19} & $\sqrt d\,\eps^{-3}$ & empirical\\
Dynamic Gibbs sampling~\cite{BGJST23} & $\sqrt d\,\eps^{-5/2}$ & empirical\\
This work, Theorem~\ref{thm:B} & $d\,\eps^{-4/3}$ & dense\\
\end{tabular}
\end{ruledtabular}
\end{table}

The gap between Eqs.~\eqref{eq:main_complexity} and~\eqref{eq:main_lower_bound} remains substantial. The optimal joint dependence on $n,m$ and $1/\eps$ is open. Narrowing this gap requires raising the lower bound or reducing the upper bound, for example by combining our $\eps^{-4/3}$ dependence with a dimension factor smaller than $d$. Estimating changes in the payoff vector between successive anchors is one possible direction, provided that the accumulated estimation errors can be controlled. More broadly, the analysis suggests that conditional bias and the reuse of estimates should be treated together when incorporating quantum estimation into adaptive classical optimization. The finite-precision construction in Sec.~\ref{sm:finite} of the SM~\cite{SM} preserves the stated accuracy guarantees and query exponents.

In conclusion, our results show how Heisenberg-scaling quantum estimation can reduce the inverse-duality-gap exponent of classical sampling from $2$ to $4/3$, yielding the entry-query bound in Eq.~\eqref{eq:main_complexity}. The analysis identifies two central ingredients: controlling conditional estimation bias and accounting for errors reused across adaptive updates. Together with the complementary quantum lower bound, these results provide a foundation for further advances in equilibrium algorithms. Closing the remaining complexity gap, reducing the costs of coherent oracle and data-structure access, and extending the approach to broader classes of saddle-point problems offer promising directions for future work.

\acknowledgments
AS acknowledges funding from DOE DE-SC0026126. BJ and RM acknowledge hospitality and financial support from the Department of Mechanical Engineering at MIT and the EZ Founder Scholarship. B.J. acknowledges financial support through a Short-Term Scientific Mission (STSM) grant from COST Action CA23130, ``Bridging High and
Low Energies in Search of Quantum Gravity'' (BridgeQG), supported
by COST (European Cooperation in Science and Technology, \url{https://www.cost.eu}). RM acknowledges financial support from the European Union (ERC StG ETQO, Grant Agreement No.\ 101165230) and Planckian srl. SL is supported by, or in part by, the U. S. Army Research Laboratory and the U. S. Army Research Office under contract/grant number W911NF2310255, and by DoE under contract DE-SC0012704. 

We acknowledge the use of LLMs for assistance in discussing and refining proof ideas and in improving the presentation; the authors are solely responsible for the proofs and results.

\bibliographystyle{apsrev4-2}
\makeatletter
\immediate\write\@auxout{\string\citation{apsrev42Control}}
\makeatother
\bibliography{refs}

\onecolumngrid
\vspace{2mm}

\clearpage
\onecolumngrid
\begin{center}
{\bfseries{\large Supplemental Material for} \\
{Approximate Nash equilibria in zero-sum games via Heisenberg-scaling quantum estimation}
}
\end{center}
\setcounter{section}{0}
\renewcommand{\thesection}{S\arabic{section}}
\setcounter{equation}{0}
\renewcommand{\theequation}{S\arabic{equation}}
\setcounter{theorem}{0}
\renewcommand{\thetheorem}{S\arabic{theorem}}
\renewcommand{\theHsection}{supp.\arabic{section}}
\renewcommand{\theHequation}{supp.\arabic{equation}}
\renewcommand{\theHtheorem}{supp.\arabic{theorem}}
\setcounter{figure}{0}
\renewcommand{\thefigure}{S\arabic{figure}}
\renewcommand{\theHfigure}{supp.\arabic{figure}}

\makeatletter
\section*{Contents}
\setcounter{tocdepth}{1}
\@starttoc{smtoc}
\let\SM@addcontentsline\addcontentsline
\renewcommand{\addcontentsline}[3]{%
  \def\SM@extension{#1}%
  \def\SM@toc{toc}%
  \ifx\SM@extension\SM@toc
    \SM@addcontentsline{smtoc}{#2}{#3}%
  \else
    \SM@addcontentsline{#1}{#2}{#3}%
  \fi
}
\makeatother

\section{Lemma~\ref{lem:E}: Low-bias quantum mean estimation}
\label{sec:proof_ME}

\begin{lemma}[Low-bias quantum mean estimation]\label{lem:E}
Fix $0<\delta\le1/4$ and $0<\rho\le\delta^2/64$.
For any probability distribution $p$, signs $s_j\in\{\pm1\}$,
and exactly encoded entries $A_{ij}\in[-1,1]$, the quantum mean-estimation routine
$\ME(\delta,\rho)$ produces an estimate $\widehat\mu\in[-2,2]$ of
$\mu=\sum_j p_js_jA_{ij}$. Conditional on any preceding history
$\mathcal H$ that fixes the inputs to the call, it satisfies
\begin{equation}
\begin{aligned}
\Pr\!\left(|\widehat\mu-\mu|>\delta\mid\mathcal H\right)
&\le\rho,\\
\left|\E[\widehat\mu-\mu\mid\mathcal H]\right|
&\le\frac{\delta^2}{8}.
\end{aligned}
\end{equation}
Each scalar estimate uses
$O\bigl(\delta^{-1}\log(1/\rho)\bigr)$ quantum oracle queries, assuming that preparing the state for $p$ and evaluating the signs require no additional queries to $A$.
\end{lemma}

The entry oracle acts on every basis state of the answer register as
\begin{equation}
O_A\ket{i}\ket{j}\ket{b}
=\ket{i}\ket{j}\ket{b\oplus\operatorname{enc}(A_{ij})},
\label{eq:ME_entry_oracle}
\end{equation}
where $\operatorname{enc}$ is a fixed-width binary encoding and $\oplus$ is bitwise XOR. The oracle acts as the identity on invalid addresses. This defines its full action and makes $O_A^\dagger=O_A$. For a rounded input, the lemma estimates the mean of the encoded entries. Section~\ref{sm:finite} accounts for the resulting perturbation of the original game.

To implement the marking unitary $W$, prepare $\sum_j\sqrt{p_j}\ket{j}$, query the encoded entry at the fixed row $i$, and rotate the flag so that the probability of outcome one conditional on $j$ is $(2+s_j A_{ij})/4$. Keep the entry register in the workspace so that $W$ uses one entry query. Thus
\begin{equation}
W\ket{0}
=\sqrt{a_{\mathrm{flag}}}\ket{1}\ket{\psi_1}
+\sqrt{1-a_{\mathrm{flag}}}\ket{0}\ket{\psi_0},
\qquad a_{\mathrm{flag}}=\frac{2+\mu}{4}.
\label{eq:ME_marking}
\end{equation}
Let $S_0=2\ket{0}\bra{0}-I$ and $S_1=I-2\Pi_{\mathrm{flag}=1}$. The Grover operator $G=WS_0W^\dagger S_1$ has eigenvalues $e^{\pm2\pi i\omega}$ on the relevant two-dimensional subspace, with $\sin^2(\pi\omega)=a_{\mathrm{flag}}$. Since $a_{\mathrm{flag}}\in[1/4,3/4]$, we choose $\omega\in[1/6,1/3]$, following the amplitude-estimation construction of Ref.~\cite{BHMT02}.

A controlled application of $G$ is implemented as $W\,\mathrm{c}(S_0)\,W^\dagger\,\mathrm{c}(S_1)$, where $\mathrm{c}(S)$ denotes the controlled version of $S$. The two marking unitaries cancel when the control is zero, so the entry oracle itself need not be controlled. The shift and repetition steps build on randomized phase estimation and its use in quantum counting and probability estimation~\cite{LuLin23,vACGN23}. Related techniques achieve small bias using other amplitude-estimation constructions~\cite{CH23,RF23}, or obtain unbiased means with an expected query budget~\cite{SidfordZhang23}. Here we analyze a folded median with a fixed number of queries, including the effects of finite precision.

For $0<\delta\le1/4$ and $0<\rho\le\delta^2/64$, we perform $r$ independent phase-estimation runs, where
\begin{equation*}
r=\min\{r'\text{ odd}:r'\ge \max(5,\lceil\log_2(8/\rho)\rceil)\}.
\end{equation*}
Choose $M$ as the smallest power of two at least $512/\delta$, and $L$ as the smallest power of two at least $1024\pi rM/\rho$. In each run, a random phase shift $\vartheta$ is sampled uniformly from $\{0,1/L,\ldots,(L-1)/L\}$ and applied to the phase-estimation register through single-qubit phase gates. The $M$ phase-estimation grid points require a register of $\log_2 M$ qubits. If the measured outcome is $o\in\{0,\ldots,M-1\}$, the corrected phase estimate is $\hat\omega=(o/M-\vartheta)\bmod1$. In the continuous-shift limit, the phase error around either eigenphase branch follows the symmetric Fej\'er distribution:
 \begin{equation}
 f_M(v)=\frac{\sin^2(\pi Mv)}{M\sin^2(\pi v)}.
 \label{eq:ME_fejer}
\end{equation}
For the $+\omega$ branch, $v=(\hat\omega-\omega)\bmod1$ denotes the circular phase-estimation error, represented in $(-1/2,1/2]$. The $-\omega$ branch gives the same folded-error distribution by symmetry. For a branch with phase $\phi\in\{\omega,1-\omega\}$, the inverse Fourier transform gives outcome $o$ with probability $f_M(o/M-\vartheta-\phi)/M$ at fixed shift $\vartheta$. For each $o$, the map from the continuous uniform shift to $(o/M-\vartheta-\phi)\bmod 1$ preserves circular measure. Summing the $M$ resulting density contributions $f_M/M$ therefore gives $f_M$. The two Grover eigenvectors are orthogonal, so measuring the phase register on $W\ket{0}$ gives a mixture of the two branch laws.

Since the Grover operator has eigenphases $\pm\omega$, the corrected phase estimates are mapped to $[0,1/2]$ through the folding function $F(u)=\min\{u,1-u\}$, which identifies the two branches as $F(\omega)=F(1-\omega)=\omega$. The folded estimates are then combined by taking their median over $r$ independent runs.

Write $X=F((\omega+v)\bmod 1)-\omega$ for the folded error. Since the folding map is $1$-Lipschitz in circular distance,
\begin{equation}
|X|=\left|F((\omega+v)\bmod 1)-\omega\right|\leq |v|.
\end{equation}
To bound the probability of a large estimation error, we define the tail probability $\bar q(u):=\Pr(|v|>u)$, which represents the probability that the absolute phase-estimation error of a single run exceeds a threshold $u>0$. Using $|\sin(\pi v)|\geq 2|v|$ for $|v|\leq 1/2$ in the Fej\'er density of Eq.~\eqref{eq:ME_fejer}, we obtain
\begin{equation}
f_M(v)
=\frac{\sin^2(\pi Mv)}{M\sin^2(\pi v)}
\leq\frac{1}{4Mv^2}.
\end{equation}
By symmetry of the Fej\'er distribution, for $0<u\leq 1/2$, integrating over both tails gives
\begin{equation}
\begin{aligned}
\bar q(u)
&=\Pr(|v|>u)\\
&=2\int_u^{1/2}f_M(v)\,dv\\
&\leq\frac{1}{2M}\int_u^{1/2}\frac{dv}{v^2}\\
&=\frac{1}{2M}\left(\frac{1}{u}-2\right)\\
&\leq\frac{1}{2Mu}.
\end{aligned}
\label{eq:ME_single_tail}
\end{equation}
Since probabilities cannot exceed unity, we conclude that
\begin{equation}
\bar q(u)\leq
\min\left\{1,\frac{1}{2Mu}\right\}.
\end{equation}
The same bound applies to the folded phase-estimation error because $|X|\leq|v|$, implying
\begin{equation}
\Pr(|X|>u)\leq\bar q(u).
\end{equation}

Considering now the error over the median, $e=\operatorname{med}_{k\le r}X_k$.
If $|e|>u$, at least $(r+1)/2$ independent runs have
$|v_k|>u$. The binomial tail bound then gives
\begin{equation}
 \Pr(|e|>u)\le
 \min\left\{1,\left(\frac{2}{Mu}\right)^{r/2}\right\}.
 \label{eq:ME_median_tail}
\end{equation}

We now bound the second moment of the median, namely the expectation of the
squared deviation of the median phase estimate
from the true phase: $\mathbb E[e^2]$.

Since $e^2$ is nonnegative, we can express its
expectation in terms of its tail probability using
the identity
\begin{equation}
\begin{aligned}
\mathbb E[e^2]
&=\mathbb E\left[
    \int_0^{|e|} 2u\,du
  \right]\\
&=\int_0^\infty
    2u\,\Pr(|e|>u)\,du,
\end{aligned}
\label{eq:ME_tail_identity}
\end{equation}
where the exchange of expectation and integration
follows from Tonelli's theorem.

Recall that the median tail satisfies
\begin{equation}
\Pr(|e|>u)
\leq
\min\left\{
1,\left(\frac{2}{Mu}\right)^{r/2}
\right\}.
\end{equation}
Considering $r\geq5$, for $u\geq 2/M$ we have
\begin{equation}
\left(\frac{2}{Mu}\right)^{r/2}
\leq
\left(\frac{2}{Mu}\right)^{5/2}.
\end{equation}
We can therefore split the integral at
$u=2/M$, using the trivial probability bound
for smaller values of $u$ and the median
concentration bound for larger ones:
\begin{equation}
\begin{aligned}
\mathbb E[e^2]
&\leq
\int_0^{2/M}2u\,du
+
\int_{2/M}^{\infty}
2u\left(\frac{2}{Mu}\right)^{5/2}du\\
&=
\frac{20}{M^2}.
\end{aligned}
\label{eq:ME_second_moment}
\end{equation}

Thus, the second moment of the median error
satisfies
\begin{equation}
\mathbb E[e^2]\leq\frac{20}{M^2}.
\end{equation}
For comparison, a single unfolded Fej\'er-distributed error has second moment $\Theta(M^{-1})$. Indeed, on $|v|\le1/2$ the inequalities $2|v|\le|\sin(\pi v)|\le\pi|v|$ bound $v^2 f_M(v)$ above and below by constant multiples of $\sin^2(\pi Mv)/M$, whose integral is $1/(2M)$.

To conclude the proof of Lemma~\ref{lem:E}, we must relate the median of the folded phase errors to the median of the unfolded errors. Although folding cannot increase the magnitude of an individual error, it may break the symmetry of its distribution and introduce a nonzero bias. We show that this bias is nevertheless of order $O(M^{-2})$, uniformly in the number $r$ of repetitions.

Let $v_k\in(-1/2,1/2]$ denote the independent, symmetrically distributed circular phase errors, with Fej\'er density $f_M$, and define
\begin{equation}
X_k=F((\omega+v_k)\bmod 1)-\omega.
\end{equation}
By symmetry of the Fej\'er density and the identity $F(1-u)=F(u)$, this expression describes the folded-error distribution for either eigenphase branch. We introduce the unfolded and folded median errors,
\begin{equation}
e_*=\operatorname{med}_{k\leq r}v_k,
\qquad
e=\operatorname{med}_{k\leq r}X_k.
\label{eq:ME_two_medians}
\end{equation}
Since the joint distribution of the unfolded errors is invariant under $v_k\mapsto-v_k$, and the median changes sign under this transformation, $e_*$ has a symmetric distribution. Consequently,
\begin{equation}
\mathbb E[e_*]=0.
\label{eq:ME_unfolded_mean}
\end{equation}
Our task is therefore to bound the difference between the expectations of the two medians.

Let $P(t)=\Pr(v_k\leq t)$ and $Q(t)=\Pr(X_k\leq t)$ denote the cumulative distribution functions of the unfolded and folded single-run errors, respectively. Since $\omega\in[1/6,1/3]$, the folding map acts as the identity around the true phase whenever $|v_k|\leq1/6$. In particular,
\begin{equation}
|v_k|\leq\frac16
\quad\Longrightarrow\quad
X_k=v_k.
\end{equation}
Coupling $X_k$ and $v_k$ through the same underlying phase error gives
\begin{equation}
\begin{aligned}
|P(t)-Q(t)|
&=\left|
\mathbb E\left[
\mathbf 1_{\{v_k\leq t\}}
-\mathbf 1_{\{X_k\leq t\}}
\right]\right|\\
&\leq\Pr(X_k\neq v_k)\\
&\leq\Pr\left(|v_k|>\frac16\right)\\
&\leq\frac3M,
\end{aligned}
\end{equation}
where $\mathbf 1$ indicates the indicator function, and the last inequality follows from Eq.~\eqref{eq:ME_single_tail}. Defining $\Delta_M=3/M$, we obtain
\begin{equation}
\|P-Q\|_\infty\leq\Delta_M.
\label{eq:ME_CDF_difference}
\end{equation}

We now relate the single-run distributions to those of their medians. Write $r=2k+1$, with $k\geq2$, and introduce the binomial tail function
\begin{equation}
H(s)=
\sum_{j=k+1}^{2k+1}
\binom{2k+1}{j}s^j(1-s)^{2k+1-j}.
\label{eq:ME_H_definition}
\end{equation}
The event that the median of $r$ independent observations is at most $t$ occurs precisely when at least $k+1$ observations are at most $t$. Hence
\begin{equation}
\Pr(e_*\leq t)=H(P(t)),
\qquad
\Pr(e\leq t)=H(Q(t)).
\label{eq:ME_median_CDFs}
\end{equation}
Differentiating the binomial sum, whose terms telescope, yields
\begin{equation}
H'(s)
=(2k+1)\binom{2k}{k}s^k(1-s)^k.
\end{equation}
Using $\binom{2k}{k}\leq4^k$, we obtain
\begin{equation}
0\leq H'(s)
\leq(2k+1)[4s(1-s)]^k,
\qquad
\int_0^1 H'(s)\,ds=1.
\label{eq:ME_H_derivative}
\end{equation}

Both median errors belong to $[-1/2,1/2]$. For a random variable $Y$ supported on this interval, its expectation can be written in terms of its cumulative distribution function $C_Y(t)=\Pr(Y\leq t)$ as
\begin{equation}
\mathbb E[Y]
=\frac12-\int_{-1/2}^{1/2}C_Y(t)\,dt.
\end{equation}
Applying this identity to $e$ and $e_*$, and using $\mathbb E[e_*]=0$, gives
\begin{equation}
\begin{aligned}
|\mathbb E[e]|
&=|\mathbb E[e]-\mathbb E[e_*]|\\
&=\left|
\int_{-1/2}^{1/2}
[H(P(t))-H(Q(t))]\,dt
\right|\\
&\leq
\int_{-1/2}^{1/2}
|H(P(t))-H(Q(t))|\,dt.
\end{aligned}
\label{eq:ME_bias_integral}
\end{equation}
Although $P$ and $Q$ differ by at most $\Delta_M=O(M^{-1})$, directly bounding $H'$ by its maximum would introduce an unwanted dependence on $r$. To obtain a bound uniform in $r$, we estimate the integral separately over three regions.

First, consider $|t|\leq1/(2M)$. Using $|\sin(\pi Mt)|\geq2M|t|$ and $|\sin(\pi t)|\leq\pi|t|$, we obtain
\begin{equation}
P'(t)=f_M(t)
=\frac{\sin^2(\pi Mt)}{M\sin^2(\pi t)}
\geq\frac{4M}{\pi^2}.
\end{equation}
For any $t$, Eq.~\eqref{eq:ME_CDF_difference} and the monotonicity of $H$ imply
\begin{equation}
|H(P(t))-H(Q(t))|
\leq
\int_{\max\{0,P(t)-\Delta_M\}}^
{\min\{1,P(t)+\Delta_M\}}
H'(s)\,ds.
\end{equation}
Denoting the contribution of this region to Eq.~\eqref{eq:ME_bias_integral} by $I_1$, substituting $u=P(t)$, and using $dt\leq\pi^2/(4M)du$, we find
\begin{equation}
\begin{aligned}
I_1
&\leq\frac{\pi^2}{4M}
\int_0^1\int_{\max\{0,u-\Delta_M\}}^
{\min\{1,u+\Delta_M\}}
H'(s)\,ds\,du\\
&\leq\frac{\pi^2}{4M}
\int_0^1 H'(s)
\left[
\int_0^1\mathbf 1_{\{|u-s|\leq\Delta_M\}}\,du
\right]ds\\
&\leq\frac{\pi^2}{4M}
\,2\Delta_M\int_0^1H'(s)\,ds\\
&=\frac{\pi^2\Delta_M}{2M}
=\frac{3\pi^2}{2M^2}.
\end{aligned}
\label{eq:ME_bias_central}
\end{equation}
The crucial point is that we have integrated $H'$ rather than replacing it by its maximum. Since its integral is unity, the resulting estimate is independent of $r$.

Next, consider $1/(2M)<|t|<16/M$. By symmetry of the Fej\'er density and the lower bound established above,
\begin{equation}
\begin{aligned}
P\left(\frac{1}{2M}\right)
&=\frac12+\int_0^{1/(2M)}f_M(t)\,dt\\
&\geq\frac12+\frac{2}{\pi^2}
>0.702.
\end{aligned}
\end{equation}
Similarly,
\begin{equation}
P\left(-\frac{1}{2M}\right)
\leq\frac12-\frac{2}{\pi^2}<0.298.
\end{equation}
Since $M\geq512/\delta$ and $\delta\leq1/4$, we have $M\geq2048$. Together with $\|P-Q\|_\infty\leq3/M$, this implies that, throughout the region under consideration, every value between $P(t)$ and $Q(t)$ lies outside $(0.31,0.69)$.

For such values $s$,
\begin{equation}
\begin{aligned}
H'(s)
&\leq(2k+1)[4s(1-s)]^k\\
&\leq(2k+1)
[4(0.31)(0.69)]^k\\
&\leq(2k+1)\left(\frac67\right)^k\\
&\leq13\left(\frac67\right)^6<6,
\end{aligned}
\end{equation}
where the penultimate inequality follows by maximizing the expression over integers $k\geq2$. Thus, the mean-value theorem and Eq.~\eqref{eq:ME_CDF_difference} give
\begin{equation}
|H(P(t))-H(Q(t))|\leq6\Delta_M.
\end{equation}
The total length of this region is $31/M$, so its contribution satisfies
\begin{equation}
\begin{aligned}
I_2
&\leq
2\int_{1/(2M)}^{16/M}
6\Delta_M\,dt\\
&=6\Delta_M\frac{31}{M}
=\frac{558}{M^2}.
\end{aligned}
\label{eq:ME_bias_intermediate}
\end{equation}

It remains to consider $16/M\leq|t|\leq1/2$. Let $s$ be any value between $P(t)$ and $Q(t)$, and set $q_0=\min\{s,1-s\}$. By symmetry and the Fej\'er density bound,
\begin{equation}
\begin{aligned}
\min\{P(t),1-P(t)\}
&=\int_{|t|}^{1/2}f_M(v)\,dv\\
&\leq\int_{|t|}^{1/2}\frac{dv}{4Mv^2}\\
&\leq\frac{1}{4M|t|}.
\end{aligned}
\end{equation}
Since $|s-P(t)|\leq\Delta_M$ and $|t|\leq1/2$, it follows that
\begin{equation}
\begin{aligned}
q_0
&\leq\frac{1}{4M|t|}+\frac3M\\
&\leq\frac{2}{M|t|}.
\end{aligned}
\end{equation}
Defining $x_0=4q_0$, we have
\begin{equation}
x_0\leq\frac8{M|t|}\leq\frac12.
\end{equation}
Using Eq.~\eqref{eq:ME_H_derivative}, $4s(1-s)\leq x_0$, and $k\geq2$, we can bound the derivative uniformly in $k$:
\begin{equation}
\begin{aligned}
H'(s)
&\leq(2k+1)x_0^k\\
&\leq\sum_{j=2}^{\infty}(2j+1)x_0^j\\
&=x_0^2\frac{5-3x_0}{(1-x_0)^2}\\
&\leq14x_0^2\\
&\leq\frac{896}{M^2t^2}.
\end{aligned}
\end{equation}
The contribution of this region is therefore bounded by
\begin{equation}
\begin{aligned}
I_3
&\leq
2\int_{16/M}^{1/2}
\frac{896\Delta_M}{M^2t^2}\,dt\\
&=\frac{1792\Delta_M}{M^2}
\left(\frac{M}{16}-2\right)\\
&\leq\frac{112\Delta_M}{M}\\
&=\frac{336}{M^2}.
\end{aligned}
\label{eq:ME_bias_outer}
\end{equation}

Combining the three contributions, we conclude that
\begin{equation}
\begin{aligned}
|\mathbb E[e]|
&\leq I_1+I_2+I_3\\
&\leq\frac{1}{M^2}
\left(\frac{3\pi^2}{2}+558+336\right)\\
&<\frac{909}{M^2}.
\end{aligned}
\label{eq:ME_folded_bias}
\end{equation}
We have therefore established the required connection between the folded and unfolded median errors: the unfolded median is exactly unbiased, while folding introduces only a quadratic-order bias, uniformly for all odd $r\geq5$.

We can now translate this result into a bound on the bias of the reconstructed payoff. Defining now $h(\omega)$ as
\begin{equation}
h(\omega)=4\sin^2(\pi\omega)-2
=-2\cos(2\pi\omega)=\mu,
\end{equation}
its derivatives satisfy
\begin{equation}
|h'(\theta)|\leq4\pi,
\qquad
|h''(\theta)|\leq8\pi^2.
\end{equation}
Taylor's theorem gives
\begin{equation}
h(\omega+e)
=h(\omega)+h'(\omega)e+R(e),
\end{equation}
where the remainder term $R(e)$ is upper bounded by
\begin{equation}
|R(e)|\leq\frac12\|h''\|_\infty e^2
\leq4\pi^2e^2.
\end{equation}
Taking expectations and applying the triangle inequality, we obtain
\begin{equation}
\begin{aligned}
|\mathbb E[h(\omega+e)]-\mu|
&\leq |h'(\omega)|\,|\mathbb E[e]|
+\mathbb E[|R(e)|]\\
&\leq4\pi|\mathbb E[e]|
+4\pi^2\mathbb E[e^2].
\end{aligned}
\end{equation}
Using Eq.~\eqref{eq:ME_folded_bias} and the previously established second-moment bound $\mathbb E[e^2]\leq20/M^2$, we find
\begin{equation}
\begin{aligned}
|\mathbb E[h(\omega+e)]-\mu|
&\leq\frac{3636\pi+80\pi^2}{M^2}\\
&<\frac{2^{14}}{M^2}\\
&\leq\frac{\delta^2}{16},
\end{aligned}
\label{eq:ME_payoff_bias}
\end{equation}
where the last inequality follows from $M\geq512/\delta$.

The same estimates also yield the required high-probability accuracy. Since $h$ is $4\pi$-Lipschitz,
\begin{equation}
|h(\omega+e)-\mu|\leq4\pi|e|.
\end{equation}
Consequently, using the median tail bound,
\begin{equation}
\begin{aligned}
\Pr\left(|h(\omega+e)-\mu|>\frac{\delta}{2}\right)
&\leq
\Pr\left(|e|>\frac{\delta}{8\pi}\right)\\
&\leq
\left(\frac{16\pi}{M\delta}\right)^{r/2}\\
&\leq\left(\frac{\pi}{32}\right)^{r/2}\\
&\leq2^{-r}
\leq\frac{\rho}{8}.
\end{aligned}
\label{eq:ME_payoff_tail}
\end{equation}
Here we used $M\geq512/\delta$ and $r\geq\log_2(8/\rho)$.

The preceding analysis assumes exact gates and a continuously distributed random phase shift. We now account for the actual estimator, which uses a finite shift grid of size $L\geq1024\pi rM/\rho$, finite-precision gates, and output rounding with precision $\nu=\delta^2/256$.

Couple a continuous shift $\vartheta$ with its discretization $\vartheta_L=\lfloor L\vartheta\rfloor/L$. Since $|\vartheta-\vartheta_L|\leq1/L$, the corresponding phase-estimation states differ in norm by at most $2\pi M/L$. By coupling the measurement outcomes of the $r$ runs, the probability that at least one outcome differs is bounded by
\begin{equation}
p_{\mathrm{grid}}
\leq\frac{2\pi rM}{L}
\leq\frac{\rho}{512}.
\end{equation}
When all outcomes agree, the corrected phases differ in circular distance by at most $1/L$. The folding map, median, and payoff reconstruction are respectively $1$-, $1$-, and $4\pi$-Lipschitz, so the reconstructed payoffs differ by at most $4\pi/L$. Since both payoffs belong to $[-2,2]$, the resulting difference in their expectations is bounded by
\begin{equation}
\begin{aligned}
B_{\mathrm{grid}}
&\leq\frac{4\pi}{L}
+4p_{\mathrm{grid}}\\
&\leq\frac{12\pi rM}{L}
\leq\frac{12\rho}{1024}.
\end{aligned}
\end{equation}

The gate precision specified in Sec.~\ref{sm:finite} ensures that the joint distribution of all shifts and outcomes differs from its ideal distribution by at most $\rho/16$ in total variation. Since the reconstructed payoff lies in $[-2,2]$, this contributes at most $\rho/4$ to its expectation and $\rho/16$ to its failure probability. Evaluating and rounding the payoff reconstruction to total additive precision $\nu$ changes the output by at most $\nu$. Projection onto $[-2,2]$ cannot increase the discrepancy from the unrounded reconstructed payoff, which lies in that interval, or from the target $\mu\in[-1,1]$.

Combining these contributions with Eq.~\eqref{eq:ME_payoff_bias}, and using $\rho\leq\delta^2/64$, gives
\begin{equation}
\begin{aligned}
|\mathbb E[\widehat\mu]-\mu|
&\leq
\frac{\delta^2}{16}
+\frac{12\rho}{1024}
+\frac{\rho}{4}
+\frac{\delta^2}{256}\\
&\leq
\delta^2\left(
\frac1{16}
+\frac{12}{65536}
+\frac1{256}
+\frac1{256}
\right)\\
&<\frac{\delta^2}{8}.
\end{aligned}
\label{eq:ME_final_bias}
\end{equation}
Moreover, the finite-grid displacement and rounding errors are each smaller than $\delta/4$, so the ideal accuracy margin of $\delta/2$ in Eq.~\eqref{eq:ME_payoff_tail} absorbs both. Hence
\begin{equation}
\begin{aligned}
\Pr(|\widehat\mu-\mu|>\delta)
&\leq
\frac{\rho}{8}
+\frac{\rho}{512}
+\frac{\rho}{16}\\
&<\rho.
\end{aligned}
\label{eq:ME_final_failure}
\end{equation}

Finally, each phase-estimation run prepares $W\ket{0}$ once and uses $M-1$ controlled Grover iterations. Thus it uses $2M-1$ entry-oracle calls, counting both directions. Since $M=\Theta(\delta^{-1})$ and $r=O(\log(1/\rho))$, the total quantum query complexity is
\begin{equation}
(2M-1)r
=O\left(\frac{\log(1/\rho)}{\delta}\right).
\end{equation}
Thus the estimator achieves $O(\delta^2)$ bias with an inverse-$\delta$ precision factor in its query bound, alongside the logarithmic dependence on $1/\rho$. Together with the high-probability accuracy guarantee, this completes the proof of Lemma~\ref{lem:E}.

\section{Lemma~\ref{lem:inner}: Convergence of the variance-reduced inner loop}\label{sm:inner}

\begin{lemma}[Variance-reduced inner loop with fixed anchor error]\label{lem:inner}
Let $\mathcal Z=\Delta^n\times\Delta^m$, fix a full-support
anchor $a\in\mathcal Z$ and an arbitrary vector $e\in\mathbb R^{n+m}$,
and let $0<\alpha\le1$. Set $\eta=\alpha/20$ and
$T_{\mathrm{in}}=\lceil80/\alpha^2\rceil$. Starting from
$w_0=a$ and $\Delta_0=0$, perform the inner iterations
in Eq.~\eqref{eq:main_inner_update}, with the epoch index suppressed, using
$\widehat g_a=g(a)+e$ and the centered classical corrections
of Eq.~\eqref{eq:main_centered_correction}. For the averaged
midpoint $w=T_{\mathrm{in}}^{-1}\sum_{t=1}^{T_{\mathrm{in}}}w_t$,
\begin{equation}
\begin{aligned}
&\E\!\left[\sup_{u\in\mathcal Z}
\left\{\langle g(w)+e,w-u\rangle-\alpha V_a(u)\right\}
\,\middle|\,a,e\right]\\
&\qquad\le-\frac{\alpha}{8}
\E\!\left[\|w-a\|^2\,\middle|\,a,e\right].
\end{aligned}
\end{equation}
The expectation is over the classical sampling in the inner loop.
\end{lemma}

We now prove Lemma~\ref{lem:inner}, extending the variance-reduced mirror-descent analysis of Carmon \textit{et al.}~\cite{CJST19} to account for a fixed error in the quantum-estimated anchor payoff vector. The main difference from the classical analysis is that the quantum anchor error is reused throughout the inner loop and can therefore be correlated with its iterates. Moreover, rather than obtaining only a nonpositive expected regularized regret, we retain a negative term proportional to the squared displacement from the anchor, which will be essential for the convergence proof of Theorem~\ref{thm:B}.

Consider a single epoch and condition on the full-support anchor $a\in\mathcal Z$, where $\mathcal Z=\Delta^n\times\Delta^m$ is the product of the two players' probability simplices, and on the quantum-estimated anchor payoff vector
\begin{equation}
\widehat g_a=g(a)+e.
\end{equation}
Here $e$ denotes the quantum estimation error, which is treated as an arbitrary fixed vector throughout the inner loop. We write $T=T_{\mathrm{in}}=\lceil80/\alpha^2\rceil$ for the number of classical inner iterations and $\eta=\alpha/20$ for their step size, with $0<\alpha\leq1$. The iterates are initialized at $w_0=a$, with the classical correction $\Delta_0=0$. For $t\geq1$, the centered correction $\Delta_t=(\Delta_t^x,\Delta_t^y)$ is a stochastic estimator of the payoff-vector difference $g(w_t)-g(a)$, constructed using the ``sampling from the difference'' technique of Ref.~\cite{CJST19}. Explicitly,
\begin{equation}
\begin{aligned}
\Delta_t^x
&=d_t^y\,\operatorname{sgn}(y_{t,J_t}-a_{J_t}^y)\,A_{:J_t},\\
\Delta_t^y
&=-d_t^x\,\operatorname{sgn}(x_{t,I_t}-a_{I_t}^x)\,A_{I_t:}^{\top},
\end{aligned}
\label{eq:L2_correction}
\end{equation}
where $d_t^x=\|x_t-a^x\|_1$ and $d_t^y=\|y_t-a^y\|_1$, and the indices $I_t$ and $J_t$ are sampled independently according to
\begin{equation}
\begin{aligned}
\Pr(I_t=i)&=\frac{|x_{t,i}-a_i^x|}{d_t^x},\\
\Pr(J_t=j)&=\frac{|y_{t,j}-a_j^y|}{d_t^y}.
\end{aligned}
\end{equation}
Whenever a denominator vanishes, the corresponding correction component is defined to be zero. Let $\mathcal F_{t-1}$ denote the information available before sampling $\Delta_t$, including the fixed anchor, its quantum estimate, and the current iterate $w_t$. By construction, the correction is conditionally unbiased:
\begin{equation}
\mathbb E[\Delta_t\mid\mathcal F_{t-1}]
=g(w_t)-g(a).
\end{equation}
Thus, $\widehat g_a+\Delta_t$ provides a variance-reduced stochastic estimate of the payoff vector at $w_t$, retaining the fixed quantum anchor error $e$. These quantities satisfy
\begin{equation}
\begin{aligned}
w_t=\arg\min_{z\in\mathcal Z}
\Bigg\{
&\langle\widehat g_a+\Delta_{t-1},z\rangle\\
&+\frac{\alpha}{2}V_a(z)
+\frac1\eta V_{w_{t-1}}(z)
\Bigg\}.
\end{aligned}
\label{eq:L2_inner_update}
\end{equation}
The returned midpoint is the average of the updated iterates,
\begin{equation}
\bar w=\frac1T\sum_{t=1}^T w_t.
\label{eq:L2_average}
\end{equation}

The centered correction $\Delta_t$ is constructed by sampling rows and columns proportionally to the absolute differences between the current strategies and the anchor. This is the ``sampling from the difference'' estimator introduced in Sec.~4.1.1 of Ref.~\cite{CJST19}. Since the payoff matrix satisfies $|A_{ij}|\leq1$, the centeredness and norm bounds established there give
\begin{equation}
\begin{aligned}
\mathbb E[\Delta_t\mid\mathcal F_{t-1}]
&=g(w_t)-g(a),\\
\|\Delta_t\|_*&\leq\|w_t-a\|,
\end{aligned}
\label{eq:L2_centered_properties}
\end{equation}
These properties follow directly from the classical estimator analysis and do not need to be re-established here.

To isolate the effect of the fixed quantum error, define
\begin{equation}
F(w)=g(w)+e,
\qquad
m_t=\|w_t-a\|,
\end{equation}
and introduce the stochastic residual
\begin{equation}
\xi_t=\Delta_t-[g(w_t)-g(a)].
\label{eq:L2_noise}
\end{equation}
For the analysis, we also consider one additional correction $\Delta_T$ sampled at $w_T$. This auxiliary sample does not affect the algorithmic iterates or their average.

By Eq.~\eqref{eq:L2_centered_properties}, the residual $\xi_t$ has conditional mean zero,
\begin{equation}
\mathbb E[\xi_t\mid\mathcal F_{t-1}]=0.
\label{eq:L2_noise_mean}
\end{equation}
Furthermore, the payoff operator is $1$-Lipschitz under the chosen primal and dual norms, so the triangle inequality gives
\begin{equation}
\begin{aligned}
\|\xi_t\|_*
&\leq\|\Delta_t\|_*
+\|g(w_t)-g(a)\|_*\\
&\leq2m_t.
\end{aligned}
\end{equation}
Combining this estimate with $\|\Delta_t\|_*\leq m_t$, we obtain
\begin{equation}
\|\Delta_t\|_*^2+\|\xi_t\|_*^2
\leq5m_t^2.
\label{eq:L2_variance_bound}
\end{equation}
This inequality is the variance-reduction property needed below: both the correction and its stochastic residual are controlled by the displacement from the anchor.

Since $\widehat g_a=g(a)+e$, the estimated payoff vector used in the inner analysis can be decomposed as
\begin{equation}
\begin{aligned}
\widehat g_a+\Delta_t
&=g(a)+e+\Delta_t\\
&=g(w_t)+e+\xi_t\\
&=F(w_t)+\xi_t.
\end{aligned}
\label{eq:L2_gradient_decomposition}
\end{equation}
This decomposition is the essential modification introduced by the quantum anchor error. Although $e$ may be biased and correlated with the iterates, it appears as a fixed additive contribution to $F$, while all stochastic fluctuations of the classical correction are contained in the conditionally centered residual $\xi_t$.

We now apply the composite mirror-descent regret inequality established in Lemma~12 of Ref.~\cite{CJST19}. Choosing the composite function
\begin{equation}
\psi(z)=
\langle\widehat g_a,z\rangle
+\frac{\alpha}{2}V_a(z),
\end{equation}
and taking the stochastic increment to be $\Delta_t$, the standard regret bound gives, for every $u\in\mathcal Z$,
\begin{equation}
\begin{aligned}
&\sum_{t=1}^T
\left\langle
F(w_t)+\xi_t+
\frac{\alpha}{2}\nabla V_a(w_t),
w_t-u
\right\rangle\\
&\quad\leq
\frac{V_a(u)}{\eta}
+\frac{\eta}{2}
\sum_{t=1}^T\|\Delta_t\|_*^2.
\end{aligned}
\label{eq:L2_first_regret}
\end{equation}
The validity of this inequality is unaffected by the fixed vector $e$, since the composite mirror-descent result holds for arbitrary linear terms in $\psi$.

The stochastic residual $\xi_t$ requires additional care because the final guarantee involves a supremum over $u\in\mathcal Z$. In particular, the maximizing comparator may depend on the entire realization of the stochastic corrections, so conditional unbiasedness alone does not justify discarding the corresponding noise term after taking the supremum.

We therefore use the auxiliary, or ``ghost'', mirror-descent sequence introduced in Appendix~B of Ref.~\cite{CJST19}. With $s_0=a$ and $\xi_0=0$, define
\begin{equation}
s_t=\arg\min_{s\in\mathcal Z}
\left\{
\langle-\xi_{t-1},s\rangle
+\frac1\eta V_{s_{t-1}}(s)
\right\}.
\label{eq:L2_ghost_update}
\end{equation}
The same mirror-descent regret inequality, applied to this auxiliary sequence, yields
\begin{equation}
\begin{aligned}
&\sum_{t=1}^T
\langle-\xi_t,w_t-u\rangle\\
&\quad\leq
\frac{V_a(u)}{\eta}
+\frac{\eta}{2}
\sum_{t=1}^T\|\xi_t\|_*^2
+M_T,
\end{aligned}
\label{eq:L2_ghost_bound}
\end{equation}
where
\begin{equation}
M_T=\sum_{t=1}^T
\langle-\xi_t,w_t-s_t\rangle.
\label{eq:L2_martingale}
\end{equation}
The derivation of Eq.~\eqref{eq:L2_ghost_bound} is identical to the ghost-iterate argument in the proof of Proposition~2 of Ref.~\cite{CJST19}, and is therefore omitted.

The important property is that both $w_t$ and $s_t$ are determined before $\Delta_t$ is sampled. Thus, conditioning on $\mathcal F_{t-1}$ and using Eq.~\eqref{eq:L2_noise_mean},
\begin{equation}
\begin{aligned}
&\mathbb E[
\langle-\xi_t,w_t-s_t\rangle
\mid\mathcal F_{t-1}]\\
&\quad=
-\left\langle
\mathbb E[\xi_t\mid\mathcal F_{t-1}],
w_t-s_t
\right\rangle=0.
\end{aligned}
\end{equation}
Consequently,
\begin{equation}
\mathbb E[M_T\mid a,e]=0.
\label{eq:L2_martingale_mean}
\end{equation}
Crucially, $M_T$ does not depend on the comparator $u$. This allows the supremum over all strategy pairs to be taken before the expectation without losing the mean-zero property.

Combining Eqs.~\eqref{eq:L2_first_regret} and \eqref{eq:L2_ghost_bound}, we obtain
\begin{equation}
\begin{aligned}
&\sum_{t=1}^T
\left\langle
F(w_t)+\frac{\alpha}{2}\nabla V_a(w_t),
w_t-u
\right\rangle\\
&\quad\leq
\frac{2V_a(u)}{\eta}
+\frac{\eta}{2}\sum_{t=1}^T
\left(
\|\Delta_t\|_*^2+\|\xi_t\|_*^2
\right)
+M_T.
\end{aligned}
\label{eq:L2_combined_regret}
\end{equation}

To isolate the effect of the entropy regularization, we use the Bregman three-point identity,
\begin{equation}
\langle\nabla V_a(w_t),w_t-u\rangle
=
V_a(w_t)+V_{w_t}(u)-V_a(u).
\label{eq:L2_three_point}
\end{equation}
Substituting this identity into Eq.~\eqref{eq:L2_combined_regret}, discarding the nonpositive contribution $-\alpha V_{w_t}(u)/2$, dividing by $T$, and subtracting $\alpha V_a(u)$ gives
\begin{equation}
\begin{aligned}
&\frac1T\sum_{t=1}^T
\langle F(w_t),w_t-u\rangle
-\alpha V_a(u)\\
&\quad\leq
\left(
\frac{2}{\eta T}-\frac{\alpha}{2}
\right)V_a(u)\\
&\qquad+
\frac1T\sum_{t=1}^T
\left[
\frac{\eta}{2}
\left(
\|\Delta_t\|_*^2+\|\xi_t\|_*^2
\right)
-\frac{\alpha}{2}V_a(w_t)
\right]
+\frac{M_T}{T}.
\end{aligned}
\label{eq:L2_regularized_regret}
\end{equation}
The corresponding nonpositive regularized-regret argument is already present in Proposition~2 and Appendix~B of Ref.~\cite{CJST19}. Here, however, we retain the negative term involving $V_a(w_t)$ rather than merely using it to show that the expected regret is nonpositive.

Since $T\geq80/\alpha^2$ and $\eta=\alpha/20$,
\begin{equation}
\begin{aligned}
\frac{2}{\eta T}-\frac{\alpha}{2}
&=\frac{40}{\alpha T}-\frac{\alpha}{2}\\
&\leq\frac{\alpha}{2}-\frac{\alpha}{2}=0.
\end{aligned}
\label{eq:L2_T_condition}
\end{equation}
The term involving $V_a(u)$ can therefore be discarded because the divergence is nonnegative.

We next use Pinsker's inequality,
\begin{equation}
V_a(w_t)\geq\frac12\|w_t-a\|^2
=\frac12m_t^2,
\end{equation}
together with Eq.~\eqref{eq:L2_variance_bound}, to obtain
\begin{equation}
\begin{aligned}
&\frac{\eta}{2}
\left(
\|\Delta_t\|_*^2+\|\xi_t\|_*^2
\right)
-\frac{\alpha}{2}V_a(w_t)\\
&\quad\leq
\frac{5\eta}{2}m_t^2
-\frac{\alpha}{4}m_t^2\\
&\quad=
\left(
\frac{5\alpha}{40}-\frac{\alpha}{4}
\right)m_t^2\\
&\quad=-\frac{\alpha}{8}m_t^2.
\end{aligned}
\label{eq:L2_negative_movement}
\end{equation}
This is the crucial strengthened estimate. The variance term is absorbed by the entropy regularization, but the chosen step size leaves a strictly negative contribution proportional to the squared movement from the anchor. In contrast with the standard nonpositive regret bound, this residual term is retained explicitly because it will cancel the positive movement contribution generated by the reused quantum anchor error in the proof of Theorem~\ref{thm:B}.

Inserting Eq.~\eqref{eq:L2_negative_movement} into Eq.~\eqref{eq:L2_regularized_regret}, we obtain, simultaneously for every $u\in\mathcal Z$,
\begin{equation}
\begin{aligned}
&\frac1T\sum_{t=1}^T
\langle F(w_t),w_t-u\rangle
-\alpha V_a(u)\\
&\quad\leq
-\frac{\alpha}{8T}
\sum_{t=1}^T\|w_t-a\|^2
+\frac{M_T}{T}.
\end{aligned}
\label{eq:L2_regret_movement}
\end{equation}

We now pass from the individual iterates to their average. For the bilinear zero-sum payoff operator $g(z)=(Ay,-A^\top x)$, we have
\begin{equation}
\langle g(z),z\rangle=0.
\end{equation}
Since $g$ is linear and $e$ is fixed, the function
\begin{equation}
z\longmapsto\langle F(z),z-u\rangle
\end{equation}
is affine for every comparator $u$. Therefore, the bilinear averaging identity used in Corollary~1 of Ref.~\cite{CJST19} extends directly to $F=g+e$, giving
\begin{equation}
\begin{aligned}
\frac1T\sum_{t=1}^T
\langle F(w_t),w_t-u\rangle
&=\langle F(\bar w),\bar w-u\rangle.
\end{aligned}
\label{eq:L2_bilinear_average}
\end{equation}
Furthermore, Jensen's inequality yields
\begin{equation}
\frac1T\sum_{t=1}^T\|w_t-a\|^2
\geq\|\bar w-a\|^2.
\label{eq:L2_jensen}
\end{equation}
Combining these relations with Eq.~\eqref{eq:L2_regret_movement} gives
\begin{equation}
\begin{aligned}
&\langle F(\bar w),\bar w-u\rangle
-\alpha V_a(u)\\
&\quad\leq
-\frac{\alpha}{8}\|\bar w-a\|^2
+\frac{M_T}{T}.
\end{aligned}
\label{eq:L2_final_pathwise}
\end{equation}

Since the right-hand side is independent of $u$, we can take the supremum over $\mathcal Z$ before taking expectations:
\begin{equation}
\begin{aligned}
&\sup_{u\in\mathcal Z}
\left\{
\langle F(\bar w),\bar w-u\rangle
-\alpha V_a(u)
\right\}\\
&\quad\leq
-\frac{\alpha}{8}\|\bar w-a\|^2
+\frac{M_T}{T}.
\end{aligned}
\end{equation}
Finally, taking conditional expectations given $a$ and $e$, and using Eq.~\eqref{eq:L2_martingale_mean}, we conclude that
\begin{equation}
\begin{aligned}
&\mathbb E\left[
\sup_{u\in\mathcal Z}
\left\{
\langle g(\bar w)+e,\bar w-u\rangle
-\alpha V_a(u)
\right\}
\,\middle|\,a,e
\right]\\
&\quad\leq
-\frac{\alpha}{8}
\mathbb E\left[
\|\bar w-a\|^2
\,\middle|\,a,e
\right],
\end{aligned}
\label{eq:L2_final}
\end{equation}

proving Lemma~\ref{lem:inner}.

\section{Lemma~\ref{lem:aux}: Coupling of the quantum estimation processes}\label{sm:coupling}

\begin{lemma}[Coupling of adaptive estimates]\label{lem:aux}
Let $0<\delta\le1/4$ and $0<\rho\le\delta^2/64$. Consider an algorithm making at most $N$ adaptively chosen calls to $\ME(\delta,\rho)$, with targets in $[-1,1]$. There exists a coupling with an auxiliary process whose target and preceding history at call $\ell$ are denoted by $\mu_\ell^\circ$ and $\mathcal F_{\ell-1}^\circ$, such that:
\begin{enumerate}
\item[(i)] Every auxiliary output satisfies
\begin{equation*}
|\widehat\mu_\ell^\circ-\mu_\ell^\circ|\le\delta,
\qquad
\left|\E[\widehat\mu_\ell^\circ-\mu_\ell^\circ\mid\mathcal F_{\ell-1}^\circ]\right|
\le\frac{\delta^2}{8}+3\rho\le\frac{\delta^2}{4}.
\end{equation*}
\item[(ii)] The real and auxiliary processes disagree during these calls with probability at most $N\rho$.
\end{enumerate}
\end{lemma}

We now prove Lemma~\ref{lem:aux}, which allows us to replace the quantum mean-estimation routine by an auxiliary estimator whose error is deterministically bounded, while controlling the difference between the resulting algorithm and the original one. This construction is necessary because Lemma~\ref{lem:E} provides a high-probability accuracy guarantee rather than an almost-sure bound. Directly conditioning on the event that all quantum estimates are accurate would generally modify their conditional distributions and could invalidate the arguments used in the proof of Theorem~\ref{thm:B}. The proof introduced below avoids this difficulty by preserving the adaptive structure of the estimation process.

Consider an algorithm that makes at most $N$ adaptively chosen calls to the quantum mean-estimation routine $\mathrm{ME}(\delta,\rho)$. Let $\mathcal F_{\ell-1}$ denote the history available immediately before the $\ell$-th call, and let $\mu_\ell\in[-1,1]$ be its target expectation, which may depend on that history. According to Lemma~\ref{lem:E}, the estimator $\widehat\mu_\ell$ satisfies
\begin{equation}
\begin{aligned}
\Pr\left(
|\widehat\mu_\ell-\mu_\ell|>\delta
\,\middle|\,\mathcal F_{\ell-1}
\right)&\leq\rho,\\
\big|
\mathbb E[
\widehat\mu_\ell-\mu_\ell
\mid\mathcal F_{\ell-1}]
\big|&\leq\frac{\delta^2}{8},
\end{aligned}
\label{eq:L3_quantum_guarantees}
\end{equation}
with $\widehat\mu_\ell\in[-2,2]$. These guarantees hold conditionally on the preceding history and therefore remain valid when the targets are selected adaptively.

We construct an auxiliary process that follows the same algorithmic operations but replaces each quantum estimator output by a clipped version of its error. Denote by $\mathcal F_{\ell-1}^{\circ}$ the auxiliary history before the $\ell$-th call, and by $\mu_\ell^{\circ}$ the corresponding target. Let $\widehat\mu_\ell^{\circ\prime}$ be the original quantum estimator evaluated on this auxiliary target. We define the auxiliary output as
\begin{equation}
\widehat\mu_\ell^\circ
=
\mu_\ell^\circ+
\operatorname{clip}_{[-\delta,\delta]}
\left(
\widehat\mu_\ell^{\circ\prime}
-\mu_\ell^\circ
\right),
\label{eq:L3_auxiliary_definition}
\end{equation}
where
\begin{equation}
\operatorname{clip}_{[-\delta,\delta]}(v)
=
\max\{-\delta,\min\{v,\delta\}\}.
\end{equation}
This construction is used only for the proof, since the exact target $\mu_\ell^\circ$ is not available to the algorithm.

By definition of the clipping operation, the auxiliary estimator satisfies
\begin{equation}
|\widehat\mu_\ell^\circ-\mu_\ell^\circ|
\leq\delta
\label{eq:L3_deterministic_accuracy}
\end{equation}
for every realization of its quantum measurement randomness. Thus, unlike the original estimator, the auxiliary estimator has an almost-sure accuracy guarantee.

We next show that the clipping operation preserves the quadratic conditional-bias bound up to a controlled correction. Introduce the event
\begin{equation}
E_\ell^\circ=
\left\{
|\widehat\mu_\ell^{\circ\prime}
-\mu_\ell^\circ|>\delta
\right\}.
\label{eq:L3_failure_event}
\end{equation}
The auxiliary output differs from the original quantum output only on $E_\ell^\circ$. Since the target belongs to $[-1,1]$ and the original estimator output belongs to $[-2,2]$, we have
\begin{equation}
|\widehat\mu_\ell^{\circ\prime}
-\mu_\ell^\circ|
\leq3.
\end{equation}
Moreover, clipping an error toward zero cannot change it by more than its original absolute value. Consequently,
\begin{equation}
\left|
\widehat\mu_\ell^\circ
-\widehat\mu_\ell^{\circ\prime}
\right|
\leq3\,\mathbf 1_{E_\ell^\circ},
\label{eq:L3_clipping_difference}
\end{equation}
where $\mathbf 1_{E_\ell^\circ}$ denotes the indicator of the event $E_\ell^\circ$.

Taking conditional expectations and applying the failure-probability guarantee of Lemma~\ref{lem:E} gives
\begin{equation}
\begin{aligned}
&\mathbb E\left[
\left|
\widehat\mu_\ell^\circ
-\widehat\mu_\ell^{\circ\prime}
\right|
\,\middle|\,\mathcal F_{\ell-1}^\circ
\right]\\
&\quad\leq
3\Pr(E_\ell^\circ\mid
\mathcal F_{\ell-1}^\circ)\\
&\quad\leq3\rho.
\end{aligned}
\label{eq:L3_clipping_expectation}
\end{equation}
We can therefore decompose the auxiliary estimation error as
\begin{equation}
\begin{aligned}
\widehat\mu_\ell^\circ-\mu_\ell^\circ
={}&
\left(
\widehat\mu_\ell^{\circ\prime}
-\mu_\ell^\circ
\right)\\
&+
\left(
\widehat\mu_\ell^\circ
-\widehat\mu_\ell^{\circ\prime}
\right).
\end{aligned}
\end{equation}
Using the triangle inequality for conditional expectations, Eq.~\eqref{eq:L3_quantum_guarantees}, and Eq.~\eqref{eq:L3_clipping_expectation}, we obtain
\begin{equation}
\begin{aligned}
&\left|
\mathbb E[
\widehat\mu_\ell^\circ-\mu_\ell^\circ
\mid\mathcal F_{\ell-1}^\circ]
\right|\\
&\quad\leq
\left|
\mathbb E[
\widehat\mu_\ell^{\circ\prime}
-\mu_\ell^\circ
\mid\mathcal F_{\ell-1}^\circ]
\right|\\
&\qquad+
\mathbb E\left[
\left|
\widehat\mu_\ell^\circ
-\widehat\mu_\ell^{\circ\prime}
\right|
\,\middle|\,\mathcal F_{\ell-1}^\circ
\right]\\
&\quad\leq
\frac{\delta^2}{8}+3\rho.
\end{aligned}
\label{eq:L3_bias_preliminary}
\end{equation}
Since the parameters satisfy $\rho\leq\delta^2/64$, it follows that
\begin{equation}
\begin{aligned}
\frac{\delta^2}{8}+3\rho
&\leq
\frac{\delta^2}{8}
+\frac{3\delta^2}{64}\\
&=\frac{11\delta^2}{64}
\leq\frac{\delta^2}{4}.
\end{aligned}
\end{equation}
Hence the auxiliary estimator satisfies the conditional-bias guarantee
\begin{equation}
\left|
\mathbb E[
\widehat\mu_\ell^\circ-\mu_\ell^\circ
\mid\mathcal F_{\ell-1}^\circ]
\right|
\leq b_\delta,
\qquad
b_\delta:=\frac{\delta^2}{4}.
\label{eq:L3_auxiliary_bias}
\end{equation}
Together, Eqs.~\eqref{eq:L3_deterministic_accuracy} and \eqref{eq:L3_auxiliary_bias} establish the first claim of Lemma~\ref{lem:aux}. The auxiliary estimator has a deterministic error bound of order $\delta$ and retains a conditional bias of order $\delta^2$, which is the crucial property required for controlling systematic quantum errors in the outer-loop analysis.

We now compare the complete trajectories of the real and auxiliary algorithms. Couple the two processes by using the same classical randomness while their histories agree. At each such call, draw one raw estimator output from their common conditional law and use it in both processes before clipping the auxiliary output. After disagreement each process continues with its own prescribed law. In particular, as long as the two processes have produced identical outputs, they have identical strategies and consequently select identical targets for their next quantum estimation calls.

Let $\tau$ denote the index of the first estimator call at which the two processes produce different outputs, with $\tau=\infty$ if no disagreement occurs. Before the first disagreement, their histories coincide. Therefore, immediately before call $\ell$, on the event $\{\tau\geq\ell\}$, the two processes have the same target:
\begin{equation}
\mu_\ell=\mu_\ell^\circ.
\label{eq:L3_equal_targets}
\end{equation}
Using the same quantum-estimation randomness, the unmodified estimator outputs also coincide:
\begin{equation}
\widehat\mu_\ell
=\widehat\mu_\ell^{\circ\prime}.
\label{eq:L3_equal_raw_outputs}
\end{equation}
It follows that the first disagreement can occur only if clipping changes the estimator output. By Eq.~\eqref{eq:L3_auxiliary_definition}, this requires
\begin{equation}
|\widehat\mu_\ell-\mu_\ell|>\delta.
\label{eq:L3_disagreement_condition}
\end{equation}
Conditioning on the common history immediately before the call, Lemma~\ref{lem:E} therefore bounds the probability of a first disagreement at that call by $\rho$. More precisely,
\begin{equation}
\Pr(\tau=\ell)
\leq
\rho\,\Pr(\tau\geq\ell)
\leq\rho.
\label{eq:L3_first_disagreement}
\end{equation}
The argument remains valid when the targets are chosen adaptively, because the conditional failure-probability guarantee holds for every target selected from the preceding history.

Applying the union bound to the possible positions of the first disagreement gives
\begin{equation}
\begin{aligned}
\Pr(\tau\leq N)
&=\sum_{\ell=1}^N\Pr(\tau=\ell)\\
&\leq N\rho.
\end{aligned}
\label{eq:L3_coupling_probability}
\end{equation}
Thus, the probability that the real and auxiliary algorithms differ at any point is at most $N\rho$. This establishes the second claim of Lemma~\ref{lem:aux}.

We finally record how the coupling transfers convergence guarantees from the auxiliary process to the actual algorithm. Let $X_{\mathrm{real}}$ and $X_{\mathrm{aux}}$ denote any corresponding output quantities that belong to $[0,B]$. If the coupled trajectories never disagree, these quantities are identical. Hence
\begin{equation}
|X_{\mathrm{real}}-X_{\mathrm{aux}}|
\leq B\,\mathbf 1_{\{\tau\leq N\}}.
\end{equation}
Taking expectations and using Eq.~\eqref{eq:L3_coupling_probability}, we obtain
\begin{equation}
\begin{aligned}
\left|
\mathbb E[X_{\mathrm{real}}]
-\mathbb E[X_{\mathrm{aux}}]
\right|
&\leq
\mathbb E[
|X_{\mathrm{real}}-X_{\mathrm{aux}}|]\\
&\leq
B\Pr(\tau\leq N)\\
&\leq BN\rho.
\end{aligned}
\label{eq:L3_expectation_transfer}
\end{equation}
Likewise, if an event involving the auxiliary output holds with probability at least $1-\beta'$, then the corresponding event for the real output holds with probability at least
\begin{equation}
1-\beta'-N\rho.
\label{eq:L3_probability_transfer}
\end{equation}

In the proof of Theorem~\ref{thm:B}, the relevant output quantity is the duality gap, which satisfies $0\leq\operatorname{Gap}(z)\leq2$. The number of scalar quantum estimator calls is at most $N=2dK$, including a virtual final midpoint estimate and outer update that do not change the returned strategy pair. We may therefore apply Eq.~\eqref{eq:L3_expectation_transfer} with $B=2$ to obtain
\begin{equation}
\begin{aligned}
&\mathbb E[
\operatorname{Gap}(\bar z_{\mathrm{real}})]\\
&\quad\leq
\mathbb E[
\operatorname{Gap}(\bar z_{\mathrm{aux}})]
+2N\rho\\
&\quad\leq
\mathbb E[
\operatorname{Gap}(\bar z_{\mathrm{aux}})]
+4dK\rho\\
&\quad\leq
\mathbb E[
\operatorname{Gap}(\bar z_{\mathrm{aux}})]
+\frac{\eps}{32},
\end{aligned}
\label{eq:L3_gap_transfer}
\end{equation}
where the final inequality follows from the prescribed choice $\rho\leq\eps/(128dK)$.

This completes the proof of Lemma~\ref{lem:aux}. The coupling permits the convergence analysis to be carried out in an auxiliary process where all quantum estimation errors are uniformly bounded and their conditional biases remain of order $\delta^2$. These properties are preserved without conditioning the entire trajectory on simultaneous estimation success. The resulting expected duality-gap bound transfers to the actual hybrid algorithm at an additive cost of at most $\eps/32$, as required in the proof of Theorem~\ref{thm:B}.

\section{Theorems~\ref{thm:B} and~\ref{thm:Bwrap}: Convergence of the hybrid classical--quantum algorithm}\label{sm:convergence}

\begin{mainresult}[Expected-gap convergence]\label{thm:B}
Let $A\in[-1,1]^{n\times m}$ be the matrix encoded by the entry oracle. Set $d=n+m$ and take $0<\eps\le1/2$.
Define $L_B=1+\ln(nm)+\ln(2d)$ and choose
\begin{equation}
\begin{aligned}
\alpha&=(\eps/16)^{1/3},
&K&=\left\lceil\frac{128\alpha L_B}{\eps}\right\rceil,\\
T_{\mathrm{in}}&=\left\lceil\frac{80}{\alpha^2}\right\rceil,
&\eta&=\frac{\alpha}{20},\\
\delta&=\frac{\sqrt{\eps\alpha}}{16},
&\rho&=\min\!\left\{\frac{\delta^2}{64},\frac{\eps}{128dK}\right\}.
\end{aligned}
\end{equation}
Then Algorithm~\ref{alg:hybrid}, initialized at the uniform strategy pair, returns
$\bar z=(\bar x,\bar y)$ satisfying
\begin{equation}
\mathbb E[\Gap(\bar z)]\le\frac{\eps}{8}.
\end{equation}
The total number of quantum entry-oracle queries and classical matrix-entry
reads is $\Otil\bigl((n+m)\eps^{-4/3}\bigr)$.
\end{mainresult}

We now prove Theorem~\ref{thm:B}, establishing the expected duality-gap guarantee and query complexity of the hybrid classical--quantum algorithm for approximate Nash equilibria of finite zero-sum games. The convergence proof combines the classical analysis of the variance-reduced proximal method developed in Ref.~\cite{CJST19} with the strengthened inner-loop guarantee established in Lemma~\ref{lem:inner}. The main challenge arises from the quantum estimation error in the anchor payoff vector, which is reused throughout each epoch and consequently becomes correlated with the classical iterates. We show that its contribution can be absorbed by the negative movement term provided by Lemma~\ref{lem:inner}. In contrast, the errors associated with the fresh quantum midpoint estimates are controlled through conditional bias bounds and martingale concentration inequalities.

Considering the already introduced payoff matrix $A\in[-1,1]^{n\times m}$, as explained in the main text, we quantify the approximation error of a Nash equilibrium using the duality gap, defined as
\begin{equation}
\begin{aligned}
\operatorname{Gap}(z)
&=\sup_{u\in\mathcal Z}
\langle g(z),z-u\rangle\\
&=\max_j(A^\top x)_j-\min_i(Ay)_i.
\end{aligned}
\label{eq:T1_gap}
\end{equation}
Since $|A_{ij}|\leq1$, this quantity belongs to $[0,2]$. We use the primal and dual norms
\begin{equation}
\|z\|^2=\|x\|_1^2+\|y\|_1^2,
\qquad
\|v\|_*^2
=\|v^x\|_\infty^2+\|v^y\|_\infty^2,
\end{equation}
together with the entropic Bregman divergence
\begin{equation}
V_a(z)=
\mathrm{KL}(x\|a^x)
+\mathrm{KL}(y\|a^y).
\end{equation}
The algorithm initializes the anchor $a_0$ at the uniform strategy pair. Consequently, the initial divergence satisfies
\begin{equation}
V_{a_0}(u)\leq D:=\ln(nm)
\end{equation}
for every $u\in\mathcal Z$.

For a target duality-gap tolerance $\eps\in(0,1/2]$, we choose
\begin{equation}
\begin{aligned}
\alpha&=\left(\frac{\eps}{16}\right)^{1/3},\\
L_B&=1+\ln(nm)+\ln(2(n+m)),\\
K&=\left\lceil\frac{128\alpha L_B}{\eps}\right\rceil,\\
T_{\mathrm{in}}&=\left\lceil\frac{80}{\alpha^2}\right\rceil,\\
\eta&=\frac{\alpha}{20},\\
\delta&=\frac{\sqrt{\eps\alpha}}{16},\\
\rho&=\min\left\{
\frac{\delta^2}{64},
\frac{\eps}{128dK}
\right\}.
\end{aligned}
\label{eq:T1_parameters}
\end{equation}
Here $\alpha$ is the entropic regularization parameter, $K$ is the number of outer epochs, and $T_{\mathrm{in}}$ and $\eta$ are the number of classical inner iterations and their step size, respectively. The parameters $\delta$ and $\rho$ specify the additive-error tolerance and failure probability of each scalar quantum mean-estimation call.

At epoch $k$, starting from the anchor $a_{k-1}$, the algorithm uses the quantum mean-estimation routine of Lemma~\ref{lem:E} to obtain
\begin{equation}
\widehat g_{a_{k-1}}
=g(a_{k-1})+e_k,
\label{eq:T1_anchor_estimate}
\end{equation}
where $e_k$ is the quantum anchor-estimation error. The estimate is computed once and reused during all $T_{\mathrm{in}}$ classical inner iterations. The classical centered correction is constructed using the sampling-from-the-difference estimator of Ref.~\cite{CJST19}. Its unbiasedness and variance properties, together with the resulting mirror-descent analysis, are incorporated into Lemma~\ref{lem:inner} and need not be repeated here.

Denote by $w_k$ the averaged midpoint returned by the inner loop. Conditional on the anchor and its quantum estimation error, Lemma~\ref{lem:inner} guarantees
\begin{equation}
\begin{aligned}
&\mathbb E\Bigg[
\sup_{u\in\mathcal Z}
\Big\{
\langle g(w_k)+e_k,w_k-u\rangle\\
&\hspace{30mm}
-\alpha V_{a_{k-1}}(u)
\Big\}
\,\Big|\,a_{k-1},e_k
\Bigg]\\
&\quad\leq
-\frac{\alpha}{8}
\mathbb E\left[
\|w_k-a_{k-1}\|^2
\,\middle|\,a_{k-1},e_k
\right].
\end{aligned}
\label{eq:T1_inner_guarantee}
\end{equation}
Importantly, this inequality holds for every fixed realization of $e_k$, without requiring the quantum anchor estimate to be unbiased. This is precisely the strengthening of the classical inner-loop guarantee needed in our setting.

After computing $w_k$, the algorithm performs a fresh quantum estimation of the midpoint payoff vector,
\begin{equation}
\widetilde g_k=g(w_k)+h_k,
\label{eq:T1_midpoint_estimate}
\end{equation}
where $h_k$ is the fresh midpoint-estimation error. The next anchor is obtained through the entropic proximal update
\begin{equation}
a_k=
\arg\min_{z\in\mathcal Z}
\left\{
\langle g(w_k)+h_k,z\rangle
+2\alpha V_{a_{k-1}}(z)
\right\}.
\label{eq:T1_outer_update}
\end{equation}
The algorithm returns the averaged midpoint
\begin{equation}
\bar z=\frac1K\sum_{k=1}^K w_k.
\label{eq:T1_output}
\end{equation}
The final midpoint payoff estimate and outer update are unnecessary for computing $\bar z$ and are omitted in the implementation.

We first address the possibility that some quantum estimates exceed their prescribed error tolerance. Lemma~\ref{lem:E} guarantees that each scalar estimator $\widehat\mu$ satisfies, conditionally on the preceding history,
\begin{equation}
\begin{aligned}
\Pr(|\widehat\mu-\mu|>\delta)&\leq\rho,\\
|\mathbb E[\widehat\mu-\mu]|&\leq\frac{\delta^2}{8},\\
\widehat\mu&\in[-2,2].
\end{aligned}
\label{eq:T1_quantum_guarantees}
\end{equation}
Because the estimates are generated adaptively, conditioning directly on the simultaneous success of all calls could invalidate the conditional mean-zero structure required later. Instead, we use the auxiliary-process coupling of Lemma~\ref{lem:aux}.

In the auxiliary process, each scalar quantum estimate is theoretically clipped to the interval of radius $\delta$ around its true target:
\begin{equation}
\widehat\mu^\circ
=
\mu+
\operatorname{clip}_{[-\delta,\delta]}
(\widehat\mu-\mu).
\label{eq:T1_auxiliary_estimate}
\end{equation}
This construction is used only for the analysis and does not require the algorithm to know $\mu$. By definition, the auxiliary error satisfies $|\widehat\mu^\circ-\mu|\leq\delta$ for every realization. Furthermore, clipping modifies the original output only on an event of conditional probability at most $\rho$. Since $\mu\in[-1,1]$ and $\widehat\mu\in[-2,2]$, the modification has magnitude at most $3$. Therefore, the conditional bias of the auxiliary estimator obeys
\begin{equation}
\begin{aligned}
\left|
\mathbb E[\widehat\mu^\circ-\mu
\mid\mathcal H]
\right|
&\leq\frac{\delta^2}{8}+3\rho\\
&\leq\frac{\delta^2}{4}
=:b_\delta,
\end{aligned}
\label{eq:T1_auxiliary_bias}
\end{equation}
where $\mathcal H$ denotes the history preceding the estimator call.

Including a virtual midpoint estimate and outer update in the final epoch, which do not alter the returned strategy pair, the algorithm makes at most $N=2dK$ scalar quantum mean-estimation calls. By Lemma~\ref{lem:aux}, the real and auxiliary processes can be coupled so that their outputs differ with probability at most $N\rho$. Since the duality gap belongs to $[0,2]$, we obtain
\begin{equation}
\begin{aligned}
\mathbb E[\operatorname{Gap}(\bar z_{\mathrm{real}})]
&\leq
\mathbb E[\operatorname{Gap}(\bar z_{\mathrm{aux}})]
+2N\rho\\
&\leq
\mathbb E[\operatorname{Gap}(\bar z_{\mathrm{aux}})]
+\frac{\eps}{32}.
\end{aligned}
\label{eq:T1_coupling}
\end{equation}
It is therefore sufficient to establish a stronger expected-gap bound for the auxiliary process. From this point onward, all errors and iterates refer to that process. In particular, every coordinate of the quantum anchor and midpoint errors lies in $[-\delta,\delta]$, so
\begin{equation}
\|e_k\|_*\leq\sqrt2\,\delta,
\qquad
\|h_k\|_*\leq\sqrt2\,\delta.
\label{eq:T1_error_norms}
\end{equation}

We now derive the inequality needed to control one outer epoch. Fix $k$ and write, for brevity,
\begin{equation}
a=a_{k-1},
\qquad
w=w_k,
\qquad
z=a_k,
\qquad
e=e_k,
\qquad
h=h_k.
\end{equation}
Define the regularized inner-loop residual
\begin{equation}
R=
\sup_{v\in\mathcal Z}
\left\{
\langle g(w)+e,w-v\rangle
-\alpha V_a(v)
\right\}.
\label{eq:T1_residual}
\end{equation}
The first-order optimality condition for the outer update, together with the standard Bregman three-point identity used in the conceptual proximal method of Ref.~\cite{CJST19}, gives
\begin{equation}
\langle g(w)+h,z-u\rangle
\leq
2\alpha
\left[
V_a(u)-V_z(u)-V_a(z)
\right]
\label{eq:T1_three_point}
\end{equation}
for every comparator $u\in\mathcal Z$. On the other hand, choosing $v=z$ in the definition of $R$ yields
\begin{equation}
\langle g(w)+e,w-z\rangle
-\alpha V_a(z)\leq R.
\end{equation}
Splitting $w-u=(w-z)+(z-u)$ and combining these two inequalities, we obtain
\begin{equation}
\begin{aligned}
\langle g(w),w-u\rangle
\leq{}&
R+2\alpha[V_a(u)-V_z(u)]\\
&-\alpha V_a(z)
-\langle e,w-z\rangle\\
&-\langle h,z-u\rangle.
\end{aligned}
\label{eq:T1_epoch_initial}
\end{equation}
The first two terms have the familiar structure of the classical proximal analysis. The remaining terms are specific to the quantum estimates and must be controlled without assuming that the reused anchor error is independent of the inner midpoint.

We first consider the anchor error $e$. Since
\begin{equation}
-\langle e,w-z\rangle
=
-\langle e,w-a\rangle
+\langle e,z-a\rangle,
\end{equation}
we can bound its two contributions separately. By Hölder's and Young's inequalities, using Eq.~\eqref{eq:T1_error_norms},
\begin{equation}
\begin{aligned}
-\langle e,w-a\rangle
&\leq\sqrt2\,\delta\|w-a\|\\
&\leq
\frac{\alpha}{8}\|w-a\|^2
+\frac{4\delta^2}{\alpha}.
\end{aligned}
\label{eq:T1_anchor_movement}
\end{equation}
For the second contribution, we combine it with the negative entropy term. Pinsker's inequality gives $V_a(z)\geq\|z-a\|^2/2$, and therefore
\begin{equation}
\begin{aligned}
&\langle e,z-a\rangle-\alpha V_a(z)\\
&\quad\leq
\sqrt2\,\delta\|z-a\|
-\frac{\alpha}{2}\|z-a\|^2\\
&\quad\leq\frac{\delta^2}{\alpha}.
\end{aligned}
\label{eq:T1_anchor_entropy}
\end{equation}
Combining these bounds,
\begin{equation}
\begin{aligned}
&-\alpha V_a(z)-\langle e,w-z\rangle\\
&\quad\leq
\frac{\alpha}{8}\|w-a\|^2
+\frac{5\delta^2}{\alpha}.
\end{aligned}
\label{eq:T1_anchor_bound}
\end{equation}
This estimate is valid for every realization of $e$ and does not use its conditional bias. The price of reusing the quantum anchor estimate is a positive movement term and a contribution proportional to $\delta^2/\alpha$.

The fresh midpoint error $h$ requires a different argument. Although $h$ is generated after $w$ has been determined, the updated anchor $z$ depends on $h$. To separate this dependence, introduce the hypothetical exact-gradient proximal point
\begin{equation}
\widehat z=
\arg\min_{v\in\mathcal Z}
\left\{
\langle g(w),v\rangle
+2\alpha V_a(v)
\right\}.
\label{eq:T1_exact_prox}
\end{equation}
Unlike $z$, the point $\widehat z$ is determined before the fresh quantum estimate is generated.

The strong convexity of the entropic regularizer implies stability of the proximal map under additive gradient perturbations:
\begin{equation}
\|z-\widehat z\|
\leq\frac{\|h\|_*}{2\alpha}.
\label{eq:T1_prox_stability}
\end{equation}
Indeed, this follows by combining the optimality conditions for $z$ and $\widehat z$ and using the strong monotonicity of the gradient of the regularizer. Consequently,
\begin{equation}
\begin{aligned}
-\langle h,z\rangle
&=-\langle h,\widehat z\rangle
-\langle h,z-\widehat z\rangle\\
&\leq
-\langle h,\widehat z\rangle
+\frac{\|h\|_*^2}{2\alpha}\\
&\leq
-\langle h,\widehat z\rangle
+\frac{\delta^2}{\alpha}.
\end{aligned}
\label{eq:T1_fresh_error_bound}
\end{equation}
The important feature is that the remaining inner product involves $\widehat z$, which is fixed before $h$ is sampled.

Substituting Eqs.~\eqref{eq:T1_anchor_bound} and \eqref{eq:T1_fresh_error_bound} into Eq.~\eqref{eq:T1_epoch_initial}, and using $-\langle h,z-u\rangle=-\langle h,z\rangle+\langle h,u\rangle$, we obtain
\begin{equation}
\begin{aligned}
\langle g(w),w-u\rangle
\leq{}&
R+\frac{\alpha}{8}\|w-a\|^2
+\frac{6\delta^2}{\alpha}\\
&+2\alpha[V_a(u)-V_z(u)]\\
&-\langle h,\widehat z\rangle
+\langle h,u\rangle.
\end{aligned}
\label{eq:T1_epoch_bound}
\end{equation}
This is the central one-epoch inequality. Compared with the classical proximal analysis, it contains an additional quantum estimation cost of order $\delta^2/\alpha$, together with two inner products involving the fresh midpoint error. Most importantly, the term depending on the displacement from the anchor has exactly the coefficient needed for cancellation by Lemma~\ref{lem:inner}.

Restoring the epoch index, the first two terms on the right-hand side of Eq.~\eqref{eq:T1_epoch_bound} satisfy
\begin{equation}
\begin{aligned}
&\mathbb E\left[
R_k+\frac{\alpha}{8}
\|w_k-a_{k-1}\|^2
\,\middle|\,a_{k-1},e_k
\right]\\
&\quad\leq0
\end{aligned}
\label{eq:T1_cancellation}
\end{equation}
by Eq.~\eqref{eq:T1_inner_guarantee}. Thus, the negative movement term established in Lemma~\ref{lem:inner} exactly absorbs the positive movement contribution introduced when controlling the correlated quantum anchor error. This cancellation is what permits a single quantum anchor estimate to be reused across all classical inner iterations.

We now sum Eq.~\eqref{eq:T1_epoch_bound} over the $K$ epochs. The bilinear averaging identity and telescoping of the Bregman divergences follow from the classical conceptual proximal-method analysis of Ref.~\cite{CJST19}. In particular,
\begin{equation}
\begin{aligned}
\langle g(\bar z),\bar z-u\rangle
&=\frac1K\sum_{k=1}^K
\langle g(w_k),w_k-u\rangle,
\end{aligned}
\end{equation}
and
\begin{equation}
\begin{aligned}
\sum_{k=1}^K
\left[
V_{a_{k-1}}(u)-V_{a_k}(u)
\right]
&\leq V_{a_0}(u)\\
&\leq D.
\end{aligned}
\end{equation}
Taking the supremum over $u$, followed by expectations, and applying Eq.~\eqref{eq:T1_cancellation}, gives
\begin{equation}
\begin{aligned}
K\mathbb E[\operatorname{Gap}(\bar z)]
\leq{}&
2\alpha D+\frac{6K\delta^2}{\alpha}\\
&-\mathbb E\left[
\sum_{k=1}^K\langle h_k,\widehat z_k\rangle
\right]\\
&+\mathbb E\left[
\sup_{u\in\mathcal Z}
\sum_{k=1}^K\langle h_k,u\rangle
\right].
\end{aligned}
\label{eq:T1_summed_bound}
\end{equation}
It remains to control the two terms containing the fresh quantum errors.

Let $\mathcal H_k$ denote the information available immediately before the midpoint payoff estimate in epoch $k$. Decompose
\begin{equation}
h_k=b_k+\zeta_k,
\qquad
b_k=\mathbb E[h_k\mid\mathcal H_k],
\label{eq:T1_noise_decomposition}
\end{equation}
so that
\begin{equation}
\mathbb E[\zeta_k\mid\mathcal H_k]=0,
\qquad
\|b_k\|_\infty\leq b_\delta.
\end{equation}
Each scalar estimate has a conditional bias bounded by $b_\delta$ given its own pre-call history, which includes $\mathcal H_k$. The tower property therefore gives the same bound conditional on $\mathcal H_k$ for every coordinate, including when estimates are made sequentially. The vector $b_k$ is $\mathcal H_k$-measurable and $\zeta_k$ is the remaining centered fluctuation.

Since $\widehat z_k$ is determined before $h_k$ is sampled, it is measurable with respect to $\mathcal H_k$. Therefore,
\begin{equation}
\mathbb E[
\langle\zeta_k,\widehat z_k\rangle
\mid\mathcal H_k]=0.
\end{equation}
Moreover, every strategy pair in $\mathcal Z$ has total $\ell_1$ norm equal to $2$. Hence
\begin{equation}
\left|
\langle b_k,\widehat z_k\rangle
\right|\leq2b_\delta,
\end{equation}
which implies
\begin{equation}
-\mathbb E\left[
\sum_{k=1}^K\langle h_k,\widehat z_k\rangle
\right]
\leq2Kb_\delta.
\label{eq:T1_predictable_bound}
\end{equation}

For the term involving the supremum over comparison strategy pairs, the bias contribution satisfies the following pathwise bound:
\begin{equation}
\sup_{u\in\mathcal Z}
\sum_{k=1}^K
\langle b_k,u\rangle
\leq2Kb_\delta.
\label{eq:T1_bias_sup}
\end{equation}
The centered contribution must be controlled uniformly over all coordinates. Each coordinate of $h_k$ belongs to $[-\delta,\delta]$, so the conditional support interval of $\zeta_{k,i}=h_{k,i}-b_{k,i}$ has length at most $2\delta$. Conditional Hoeffding's lemma therefore gives
\begin{equation}
\mathbb E\left[
e^{\lambda\zeta_{k,i}}
\mid\mathcal H_k
\right]
\leq
\exp\left(\frac{\lambda^2\delta^2}{2}\right)
\label{eq:T1_hoeffding}
\end{equation}
for every real $\lambda$. By iteration of conditional expectations, the cumulative centered noise
\begin{equation}
S_i=\sum_{k=1}^K\zeta_{k,i}
\end{equation}
satisfies
\begin{equation}
\mathbb E[e^{\lambda S_i}]
\leq
\exp\left(\frac{K\lambda^2\delta^2}{2}\right).
\end{equation}
The standard log-sum-exp argument, applied to the $d$ coordinate sums and their negatives, yields
\begin{equation}
\mathbb E\left[\max_{1\leq i\leq d}|S_i|\right]
\leq
\delta\sqrt{2K\ln(2d)}.
\label{eq:T1_maximum_bound}
\end{equation}
Since a comparison strategy pair consists of two probability distributions,
\begin{equation}
\begin{aligned}
\sup_{u\in\mathcal Z}
\sum_{k=1}^K\langle\zeta_k,u\rangle
&=
\max_i S_i^x+\max_j S_j^y\\
&\leq2\max_{1\leq i\leq d}|S_i|.
\end{aligned}
\end{equation}
Consequently,
\begin{equation}
\mathbb E\left[
\sup_{u\in\mathcal Z}
\sum_{k=1}^K\langle\zeta_k,u\rangle
\right]
\leq
2\delta\sqrt{2K\ln(2d)}.
\label{eq:T1_martingale_bound}
\end{equation}
At fixed $\delta$ and $d$, the bound in Eq.~\eqref{eq:T1_martingale_bound} grows as $\delta\sqrt K$, whereas summing absolute errors would give $O(K\delta)$. Thus the centered fluctuations accumulate sublinearly in the number $K$ of epochs.

Substituting Eqs.~\eqref{eq:T1_predictable_bound}, \eqref{eq:T1_bias_sup}, and \eqref{eq:T1_martingale_bound} into Eq.~\eqref{eq:T1_summed_bound}, and recalling that $b_\delta=\delta^2/4$, we obtain
\begin{equation}
\begin{aligned}
\mathbb E[\operatorname{Gap}(\bar z_{\mathrm{aux}})]
\leq{}&
\frac{2\alpha D}{K}
+\frac{6\delta^2}{\alpha}\\
&+\delta^2
+2\delta\sqrt{\frac{2\ln(2d)}{K}}.
\end{aligned}
\label{eq:T1_master_bound}
\end{equation}
This inequality separates the total error into four contributions: the optimization error inherited from the classical proximal method, the cost of absorbing the quantum estimation errors, the conditional bias of the quantum midpoint estimator, and the fluctuations of its centered error.

We now verify that the parameter choices in Eq.~\eqref{eq:T1_parameters} make each contribution sufficiently small. Since $D\leq L_B$ and $K\geq128\alpha L_B/\eps$,
\begin{equation}
\frac{2\alpha D}{K}\leq\frac{\eps}{64}.
\end{equation}
Using $\delta^2=\eps\alpha/256$ gives
\begin{equation}
\frac{6\delta^2}{\alpha}
=\frac{6\eps}{256},
\qquad
\delta^2\leq\frac{\eps}{256}.
\end{equation}
Finally, the fact that $L_B\geq\ln(2d)$ implies
\begin{equation}
\begin{aligned}
2\delta\sqrt{\frac{2\ln(2d)}{K}}
&\leq
\frac{\eps}{64}
\sqrt{\frac{\ln(2d)}{L_B}}\\
&\leq\frac{\eps}{64}.
\end{aligned}
\end{equation}
Combining these estimates in Eq.~\eqref{eq:T1_master_bound}, we conclude that
\begin{equation}
\begin{aligned}
\mathbb E[\operatorname{Gap}(\bar z_{\mathrm{aux}})]
&\leq
\frac{\eps}{64}
+\frac{6\eps}{256}
+\frac{\eps}{256}
+\frac{\eps}{64}\\
&=\frac{15\eps}{256}.
\end{aligned}
\label{eq:T1_auxiliary_gap}
\end{equation}
Returning to the actual algorithm through the coupling inequality \eqref{eq:T1_coupling}, we obtain
\begin{equation}
\begin{aligned}
\mathbb E[\operatorname{Gap}(\bar z_{\mathrm{real}})]
&\leq
\frac{15\eps}{256}
+\frac{\eps}{32}\\
&=\frac{23\eps}{256}
<\frac{\eps}{8}.
\end{aligned}
\label{eq:T1_final_gap}
\end{equation}
This establishes the expected duality-gap guarantee of Theorem~\ref{thm:B}.

It remains to determine the query complexity. Each epoch requires one quantum estimation of the anchor payoff vector and $T_{\mathrm{in}}$ classical inner-loop iterations. Every epoch except the final one also requires a quantum estimation of the midpoint payoff vector. Therefore, the algorithm performs $2K-1$ quantum payoff-vector estimations in total. Each vector has $d=n+m$ coordinates.

By Lemma~\ref{lem:E}, estimating a scalar payoff expectation with additive-error tolerance $\delta$ and failure probability $\rho$ requires $O(\delta^{-1}\log(1/\rho))$ coherent oracle queries. In particular, with the phase-estimation parameters $M=\Theta(\delta^{-1})$ and $r=\Theta(\log(1/\rho))$, the total quantum query count is bounded by
\begin{equation}
Q_{\mathrm{quantum}}
\leq d(2K-1)(2M-1)r.
\label{eq:T1_quantum_count}
\end{equation}
The centered correction used in each classical inner iteration accesses one row and one column of the payoff matrix, requiring $O(d)$ classical entry reads, as established in the sampling-from-the-difference construction of Ref.~\cite{CJST19}. Since the initialization $\Delta_0=0$ requires no sampling, the total number of classical entry reads is bounded by
\begin{equation}
Q_{\mathrm{classical}}
=O\left(dK(T_{\mathrm{in}}-1)\right).
\label{eq:T1_classical_count}
\end{equation}
Combining both contributions and suppressing logarithmic factors the total query complexity reads
\begin{equation}
\begin{aligned}
Q_{\mathrm{tot}}
&=\widetilde O\left(
\frac{dK}{\delta}
+dKT_{\mathrm{in}}
\right)\\
&=\widetilde O\left[
d\left(
\frac{\sqrt{\alpha}}{\eps^{3/2}}
+\frac1{\alpha\eps}
\right)
\right],
\end{aligned}
\label{eq:T1_total_cost}
\end{equation}
where we used $K=\widetilde O(\alpha/\eps)$, $T_{\mathrm{in}}=\Theta(\alpha^{-2})$, and $\delta=\Theta(\sqrt{\eps\alpha})$ for the prescribed parameter regime.

The first contribution in Eq.~\eqref{eq:T1_total_cost} represents quantum payoff estimation, while the second represents the classical variance-reduced inner iterations. Balancing the two terms gives
\begin{equation}
\frac{\sqrt{\alpha}}{\eps^{3/2}}
\asymp
\frac1{\alpha\eps},
\end{equation}
or equivalently
\begin{equation}
\alpha^{3/2}\asymp\eps^{1/2}.
\end{equation}
Balancing these two cost terms yields
\begin{equation}
\alpha=\Theta(\eps^{1/3}),
\end{equation}
as realized by the prescribed choice $\alpha=(\eps/16)^{1/3}$. Substituting this value into Eq.~\eqref{eq:T1_total_cost} yields
\begin{equation}
Q_{\mathrm{tot}}=
\widetilde O\left(
(n+m)\eps^{-4/3}
\right).
\label{eq:T1_final_complexity}
\end{equation}

The entry-query count permits any implementation of strategy state preparation that makes no queries to $A$. For an operation bound, assume classical writes and coherent reads from a data structure storing subtree probability masses in a binary tree~\cite{GroverRudolph02,KP17,vAG19}. Building the two trees for an anchor or midpoint takes $O(d)$ additions and $O(d)$ words. Coherent lookups and rotations with the ratios of child and parent masses prepare $\sum_j\sqrt{p_j}\ket{j}$ in $O(\log d)$ tree levels, and the same tree is reused for all relevant coordinates. Tree construction over the run costs $O(dK)$. With this memory model, logarithmic-width entry encodings, polylogarithmic entry-oracle access cost, and the precision bounds in Sec.~\ref{sm:finite}, the operation count is $\Otil(d\eps^{-4/3})$ with $\Otil(d)$ bits of strategy storage. This count excludes building the supplied entry oracle and the hardware cost of the coherent memory.

The reduction from classical sampling's $\Otil((n+m)\eps^{-2})$ entry-query bound to $\Otil((n+m)\eps^{-4/3})$ results from two complementary mechanisms. First, variance-reduced mirror descent allows the quantum anchor payoff estimate to be reused across many classical updates, each requiring $O(n+m)$ entry reads and no additional quantum calls; Lemma~\ref{lem:inner} ensures that the correlation between the fixed quantum anchor error and the resulting iterates does not compromise convergence. Second, the quantum mean estimator has conditional bias of order $\delta^2$, permitting scalar additive-error tolerance $\delta=\Theta(\sqrt{\eps\alpha})$ while keeping the systematic-error contribution within the target expected gap $\eps/8$. The remaining fluctuations of the fresh midpoint estimates are controlled by martingale concentration.

Together, these properties establish the expected duality-gap guarantee and the query complexity claimed in Theorem~\ref{thm:B}.

We next establish the corresponding high-probability guarantee.
\label{sm:high-probability}

\begin{mainresult}[High-probability convergence]\label{thm:Bwrap}
Under the assumptions of Theorem~\ref{thm:B}, let $0<\beta<1/2$.
Run
\begin{equation}
N_{\mathrm{rep}}=\left\lceil\frac{\ln(2/\beta)}{\ln4}\right\rceil
\end{equation}
independent copies of Algorithm~\ref{alg:hybrid}, using the parameters of
Theorem~\ref{thm:B}. For each candidate, estimate all $d=n+m$ payoff
coordinates with the quantum estimator at additive-error tolerance
$\delta_{\mathrm v}=\eps/12$ and failure probability
$\rho_{\mathrm v}=\min\{\eps^2/9216,\,\beta/(4dN_{\mathrm{rep}})\}$
per coordinate. Return the first candidate whose estimated duality gap
is at most $2\eps/3$, or an arbitrary candidate if none is accepted.
Then the returned strategy pair $\bar z_{\mathrm{out}}$ satisfies
\begin{equation}
\Pr\!\left(\Gap(\bar z_{\mathrm{out}})\le\eps\right)\ge1-\beta,
\end{equation}
with total entry-query complexity
$Q_{\mathrm{HP}}=\Otil(d\eps^{-4/3}L_\beta+d\eps^{-1}L_\beta^2)$, where
$L_\beta=\ln(1/\beta)$ and the hidden factors are polylogarithmic
in $d$ and $1/\eps$.
\end{mainresult}

We now prove Theorem~\ref{thm:Bwrap}, which strengthens the convergence guarantee of Theorem~\ref{thm:B} by showing that the hybrid classical--quantum algorithm can produce an $\eps$-approximate Nash equilibrium with arbitrarily high confidence. While Theorem~\ref{thm:B} establishes an upper bound on the expected duality gap, it does not exclude the possibility of individual executions returning strategies with larger approximation errors. We overcome this limitation by running independent copies of the algorithm and verifying their outputs using the quantum mean-estimation routine of Lemma~\ref{lem:E}. The resulting procedure preserves the $\eps^{-4/3}$ dependence at fixed confidence. We bound the dependence on $\beta$ explicitly below.

Let $\beta\in(0,1/2)$ denote the prescribed failure probability. By Theorem~\ref{thm:B}, a single execution of the algorithm returns a strategy pair $\bar z\in\mathcal Z$ satisfying
\begin{equation}
\mathbb E[\operatorname{Gap}(\bar z)]
\leq\frac{\eps}{8}.
\label{eq:T2_expected_gap}
\end{equation}
Since the duality gap is nonnegative, Markov's inequality implies
\begin{equation}
\begin{aligned}
\Pr\left(
\operatorname{Gap}(\bar z)>\frac{\eps}{2}
\right)
&\leq
\frac{\mathbb E[\operatorname{Gap}(\bar z)]}{\eps/2}\\
&\leq
\frac{\eps/8}{\eps/2}\\
&=\frac14.
\end{aligned}
\label{eq:T2_markov}
\end{equation}
Consequently, each independent execution produces a strategy pair with duality gap at most $\eps/2$ with probability at least $3/4$.

We amplify this constant success probability by performing
\begin{equation}
N_{\mathrm{rep}}
=
\left\lceil
\frac{\ln(2/\beta)}{\ln4}
\right\rceil
\label{eq:T2_repetitions}
\end{equation}
independent executions of the algorithm. Denote their outputs by $\bar z^{(1)},\ldots,\bar z^{(N_{\mathrm{rep}})}$. Since the executions use independent randomness, the probability that every candidate has duality gap greater than $\eps/2$ is bounded by
\begin{equation}
\begin{aligned}
&\Pr\left(
\bigcap_{s=1}^{N_{\mathrm{rep}}}
\left\{
\operatorname{Gap}(\bar z^{(s)})>
\frac{\eps}{2}
\right\}
\right)\\
&\quad\leq
\left(\frac14\right)^{N_{\mathrm{rep}}}\\
&\quad\leq\frac{\beta}{2}.
\end{aligned}
\label{eq:T2_repetition_failure}
\end{equation}
Thus, with probability at least $1-\beta/2$, at least one candidate has duality gap at most $\eps/2$. However, the algorithm does not know which candidate satisfies this condition, so an additional verification step is necessary.

Recall that for a strategy pair $z=(x,y)$, the duality gap is
\begin{equation}
\operatorname{Gap}(z)
=
\max_{1\leq j\leq m}(A^\top x)_j
-
\min_{1\leq i\leq n}(Ay)_i.
\label{eq:T2_gap_definition}
\end{equation}
We estimate all $d=n+m$ coordinates of the two payoff vectors $A^\top x$ and $Ay$ using the quantum mean-estimation routine $\mathrm{ME}(\delta_{\mathrm v},\rho_{\mathrm v})$, with verification parameters
\begin{equation}
\delta_{\mathrm v}=\frac{\eps}{12},
\qquad
\rho_{\mathrm v}
=
\min\left\{
\frac{\eps^2}{9216},
\frac{\beta}{4dN_{\mathrm{rep}}}
\right\}.
\label{eq:T2_verification_parameters}
\end{equation}
These parameters satisfy $\rho_{\mathrm v}\leq\delta_{\mathrm v}^2/64$, so the guarantees of Lemma~\ref{lem:E} apply to every verification estimate.

For the $s$-th candidate, let $\widehat p^{(s)}\in\mathbb R^m$ and $\widehat q^{(s)}\in\mathbb R^n$ denote the estimated vectors $A^\top x^{(s)}$ and $Ay^{(s)}$, respectively. Define the estimated duality gap as
\begin{equation}
\widehat{\operatorname{Gap}}(\bar z^{(s)})
=
\max_j\widehat p_j^{(s)}
-
\min_i\widehat q_i^{(s)}.
\label{eq:T2_estimated_gap}
\end{equation}
If all verification estimates for this candidate are accurate within $\delta_{\mathrm v}$, then
\begin{equation}
\begin{aligned}
\left|
\max_j\widehat p_j^{(s)}
-\max_j(A^\top x^{(s)})_j
\right|
&\leq\delta_{\mathrm v},\\
\left|
\min_i\widehat q_i^{(s)}
-\min_i(Ay^{(s)})_i
\right|
&\leq\delta_{\mathrm v}.
\end{aligned}
\end{equation}
It follows from the triangle inequality that
\begin{equation}
\begin{aligned}
&\left|
\widehat{\operatorname{Gap}}(\bar z^{(s)})
-\operatorname{Gap}(\bar z^{(s)})
\right|\\
&\quad\leq
2\delta_{\mathrm v}
=\frac{\eps}{6}.
\end{aligned}
\label{eq:T2_gap_accuracy}
\end{equation}
Therefore, estimating every payoff coordinate with additive error at most $\eps/12$ is sufficient to estimate the complete duality gap with additive error at most $\eps/6$.

The verification targets may depend on the previously generated candidates and estimation outcomes. Nevertheless, the conditional accuracy guarantee of Lemma~\ref{lem:E} remains valid for each adaptive call. Since at most $dN_{\mathrm{rep}}$ scalar estimates are needed, a union bound shows that the probability of at least one inaccurate verification estimate is at most
\begin{equation}
\begin{aligned}
\Pr(\text{verification failure})
&\leq dN_{\mathrm{rep}}\rho_{\mathrm v}\\
&\leq\frac{\beta}{4}.
\end{aligned}
\label{eq:T2_verification_failure}
\end{equation}
Consequently, with probability at least $1-\beta/4$, every candidate's estimated gap differs from its true gap by at most $\eps/6$.

We now specify the selection rule. The algorithm examines the independently generated candidates and returns the first strategy pair satisfying
\begin{equation}
\widehat{\operatorname{Gap}}(\bar z^{(s)})
\leq\frac{2\eps}{3}.
\label{eq:T2_acceptance}
\end{equation}
If no candidate satisfies this condition, the procedure returns an arbitrary candidate; such an outcome will be included in the failure probability.

Suppose that all verification estimates are accurate. If a candidate satisfies
\begin{equation}
\operatorname{Gap}(\bar z^{(s)})
\leq\frac{\eps}{2},
\end{equation}
then Eq.~\eqref{eq:T2_gap_accuracy} implies
\begin{equation}
\begin{aligned}
\widehat{\operatorname{Gap}}(\bar z^{(s)})
&\leq
\operatorname{Gap}(\bar z^{(s)})
+\frac{\eps}{6}\\
&\leq
\frac{\eps}{2}+\frac{\eps}{6}\\
&=\frac{2\eps}{3}.
\end{aligned}
\label{eq:T2_good_candidate_accepted}
\end{equation}
Thus, every candidate with true gap at most $\eps/2$ is accepted by the verification procedure.

Conversely, if a candidate satisfies the acceptance condition in Eq.~\eqref{eq:T2_acceptance}, then its true gap is bounded by
\begin{equation}
\begin{aligned}
\operatorname{Gap}(\bar z^{(s)})
&\leq
\widehat{\operatorname{Gap}}(\bar z^{(s)})
+\frac{\eps}{6}\\
&\leq
\frac{2\eps}{3}+\frac{\eps}{6}\\
&=\frac{5\eps}{6}\\
&<\eps.
\end{aligned}
\label{eq:T2_accepted_gap}
\end{equation}
Hence, whenever verification succeeds, every accepted strategy pair is an $\eps$-approximate Nash equilibrium.

Combining these observations, the selection procedure can fail to return an $\eps$-approximate Nash equilibrium only if either all independent executions produce candidates with gap greater than $\eps/2$, or at least one quantum verification estimate is inaccurate. Applying the union bound together with Eqs.~\eqref{eq:T2_repetition_failure} and \eqref{eq:T2_verification_failure}, we conclude that
\begin{equation}
\begin{aligned}
&\Pr\left(
\operatorname{Gap}(\bar z_{\mathrm{out}})>\eps
\right)\\
&\quad\leq
\Pr\left(
\text{all candidates have gap}>\frac{\eps}{2}
\right)\\
&\qquad+
\Pr(\text{verification failure})\\
&\quad\leq
\frac{\beta}{2}+\frac{\beta}{4}\\
&=\frac{3\beta}{4}
<\beta.
\end{aligned}
\label{eq:T2_total_failure}
\end{equation}
Therefore,
\begin{equation}
\Pr\left(
\operatorname{Gap}(\bar z_{\mathrm{out}})
\leq\eps
\right)
\geq1-\beta.
\label{eq:T2_high_probability}
\end{equation}
This establishes the high-probability convergence guarantee of Theorem~\ref{thm:Bwrap}.

It remains to bound the query complexity of the repeated and verified algorithm. Let $Q_{\mathrm{tot}}$ denote the deterministic query upper bound for one execution of the algorithm from Theorem~\ref{thm:B}. With the prescribed choice $\alpha=(\eps/16)^{1/3}$, we have
\begin{equation}
Q_{\mathrm{tot}}
=
\widetilde O\left(
d\eps^{-4/3}
\right).
\label{eq:T2_single_run_cost}
\end{equation}

The verification of one candidate requires estimating $d$ payoff coordinates with additive-error tolerance $\delta_{\mathrm v}=\eps/12$. By Lemma~\ref{lem:E}, each scalar estimate uses
\begin{equation}
O\left(
\frac{\log(1/\rho_{\mathrm v})}{\delta_{\mathrm v}}
\right)
\end{equation}
coherent oracle queries. Therefore, the verification query cost per candidate is
\begin{equation}
\begin{aligned}
Q_{\mathrm{ver}}
&=
O\left(
\frac{d\log(1/\rho_{\mathrm v})}{\delta_{\mathrm v}}
\right)\\
&=
O\!\left(d\eps^{-1}\big[\ln(d/\eps)+L_\beta\big]\right).
\end{aligned}
\label{eq:T2_verification_cost}
\end{equation}
The data structures required to prepare the candidate probability distributions can be constructed once per candidate and do not change the leading soft-order complexity.

Since the procedure performs at most $N_{\mathrm{rep}}$ independent executions, its total query count is deterministically bounded by
\begin{equation}
Q_{\mathrm{HP}}
\leq
N_{\mathrm{rep}}
\left[
Q_{\mathrm{tot}}+Q_{\mathrm{ver}}
\right].
\label{eq:T2_total_queries}
\end{equation}
Since $N_{\mathrm{rep}}=O(L_\beta)$ and $\ln N_{\mathrm{rep}}=O(L_\beta)$, the prescribed verification tolerance obeys $\ln(1/\rho_{\mathrm v})=O(\ln(d/\eps)+L_\beta)$. Substituting Eq.~\eqref{eq:T2_verification_cost} and the single-run bound into Eq.~\eqref{eq:T2_total_queries} gives
\begin{equation}
Q_{\mathrm{HP}}
=
\widetilde O\left(
d\eps^{-4/3} L_\beta+d\eps^{-1}L_\beta^2
\right).
\label{eq:T2_final_complexity}
\end{equation}
The $d\eps^{-1}L_\beta^2$ term accounts for both the number of candidates and the reliability required of each verification. At any fixed confidence the total has the same leading inverse-gap exponent as one run.

\section{Theorem~\ref{thm:lb}: Quantum query lower bound}\label{sm:lb}

\begin{mainresult}[Quantum entry-query lower bound]\label{thm:lb}
Let $n,m\ge2$ and $0<\eps\le1/8$. Consider a quantum algorithm with coherent entry-oracle access to $A$ and its inverse, as in Eq.~\eqref{eq:ME_entry_oracle}. Suppose that, for every $A\in\{\pm1\}^{n\times m}$, the algorithm outputs classical mixed strategies $(x,y)\in\Delta^n\times\Delta^m$ satisfying $\Gap(x,y)\le\eps$ with probability at least $2/3$. Its worst-case number of entry-oracle queries is
\begin{equation}
Q=\Omega\!\left(
\sqrt{\max\{n,m\}\min\{n,m,1/\eps\}}
\right).
\label{eq:LB_theorem}
\end{equation}
The bound therefore also holds when the allowed input matrices have arbitrary entries in $[-1,1]$.
\end{mainresult}

We now prove Theorem~\ref{thm:lb}, establishing a limitation that applies independently of the quantum estimator and the optimization method used in the preceding sections. The proof constructs a family of games from hidden sign strings and reduces a decision problem on those strings to equilibrium computation. Each string generates a reverse-circulant block of the payoff matrix. Exactly one block has a slightly larger mean than the others, and any returned strategy pair with duality gap at most $\eps$ must assign most of its column probability to that block. Consequently, the classical equilibrium output reveals which half of the blocks contains the distinguished, or marked, block. Ambainis' adversary bound then gives a lower bound on the number of queries needed to obtain this information.

We give the adversary bound and its relevant proof first, and then derive each step of the reduction. The parameters $N,K,L,w$ introduced below are local to this construction: in particular, $K$ counts blocks rather than optimization epochs. We denote the marked block's payoff advantage by $\gamma$ and the degree of the adversary relation by $D_{\mathcal R}$.

To state the query lower bound used in the proof, consider an input $s=(s_1,\ldots,s_M)\in\{\pm1\}^M$. Its entries are accessed through the reversible sign oracle
\begin{equation}
O_s|i,b,\zeta\rangle
=|i,b\mathbin{\oplus}(s_i+1)/2,\zeta\rangle,
\label{eq:LB_sign_oracle}
\end{equation}
where $b$ is an answer qubit, $\zeta$ denotes the remaining workspace, and $\oplus$ is addition modulo two. By linearity, this oracle can be queried on any superposition of addresses. The following theorem is the local-multiplicity form of Ambainis' adversary bound~\cite[Thm.~6]{Ambainis02}.

\begin{theorem}[Ambainis' adversary bound~\cite{Ambainis02}]\label{thm:lb-ambainis}
Let $f:\mathcal D\to\{0,1\}$, where $\mathcal D\subseteq\{\pm1\}^M$. Choose nonempty sets $X\subseteq f^{-1}(0)$, $Y\subseteq f^{-1}(1)$ and a relation $\mathcal R\subseteq X\times Y$. Suppose every $s\in X$ has at least $d_X$ neighbours in $Y$, and every $t\in Y$ has at least $d_Y$ neighbours in $X$, where $d_X,d_Y>0$. Define
\begin{equation}
\begin{aligned}
\ell_{s,i}&=\bigl|\{t\in Y:(s,t)\in\mathcal R,\ s_i\ne t_i\}\bigr|,\\
\ell_{t,i}&=\bigl|\{s\in X:(s,t)\in\mathcal R,\ s_i\ne t_i\}\bigr|,
\end{aligned}
\label{eq:LB_local_counts}
\end{equation}
and
\begin{equation}
\ell_{\max}
=\max_{\substack{(s,t)\in\mathcal R,\ 1\le i\le M\\s_i\ne t_i}}
\ell_{s,i}\ell_{t,i}.
\label{eq:LB_local_product}
\end{equation}
Any quantum algorithm computing $f$ with probability at least $2/3$ on every input in $\mathcal D$ has worst-case query complexity
\begin{equation}
\Omega\!\left(\sqrt{\frac{d_Xd_Y}{\ell_{\max}}}\right).
\label{eq:LB_ambainis}
\end{equation}
\end{theorem}

The sets $X$ and $Y$ contain inputs requiring opposite answers, and the relation $\mathcal R$ specifies which such inputs will be compared. The degrees $d_X,d_Y$ lower-bound their total numbers of neighbours. In contrast, $\ell_{s,i}$ and $\ell_{t,i}$ count neighbours that can be distinguished from the respective fixed input by querying a particular position $i$. Thus the denominator measures how much of the relation a query at one position can distinguish. The product in Eq.~\eqref{eq:LB_local_product} is taken at the same differing position of the same related pair. This detail is essential below: the two multiplicities can be large at different positions, and taking their global maxima separately would give a weaker estimate.

For completeness, we prove the regular case needed for our construction, in which every input on either side has exactly $D_{\mathcal R}$ neighbours. Counting the edges from the two sides gives
\begin{equation}
|\mathcal R|=D_{\mathcal R}|X|=D_{\mathcal R}|Y|,
\qquad |X|=|Y|=:S.
\end{equation}
All random choices and intermediate measurements can be kept coherently in additional registers. Branches with fewer than $Q$ queries can be padded to $Q$ rounds by using the sign oracle on the bit-flip invariant answer state $\ket{+}$. We may therefore describe the algorithm by pure states $|\psi_s^{(q)}\rangle$ after round $q$, with a common number of rounds $Q$. To measure how well it distinguishes related inputs, define the progress quantity
\begin{equation}
W_q=\frac1S\sum_{(s,t)\in\mathcal R}
\operatorname{Re}\langle\psi_s^{(q)}|\psi_t^{(q)}\rangle.
\label{eq:LB_progress}
\end{equation}
Before the first query, the state is independent of the input, so every overlap is one and $W_0=|\mathcal R|/S=D_{\mathcal R}$. At the end, related inputs must lead to opposite answers with probability at least $2/3$. Let $P$ project onto the subspace corresponding to output zero, and write $p_s=\|P\psi_s^{(Q)}\|^2$. Correctness implies $p_s\ge2/3$ for $s\in X$ and $p_t\le1/3$ for $t\in Y$. Resolving the overlap into the two orthogonal output subspaces and applying Cauchy--Schwarz gives
\begin{equation}
\begin{aligned}
|\langle\psi_s^{(Q)}|\psi_t^{(Q)}\rangle|
&\le\sqrt{p_sp_t}+\sqrt{(1-p_s)(1-p_t)}\\
&\le\frac{2\sqrt2}{3}=:c_0<1.
\end{aligned}
\label{eq:LB_final_overlap}
\end{equation}
The last expression is maximal at $p_s=2/3$ and $p_t=1/3$. Hence $W_Q\le c_0D_{\mathcal R}$, and the computation must decrease $W_q$ by at least $(1-c_0)D_{\mathcal R}$. The constant $c_0<1$ depends only on the allowed error probability.

Input-independent unitaries preserve inner products, so only queries change $W_q$. Immediately before one query, write the state using generally unnormalized conditional vectors $|\phi_{s,i}\rangle$:
\begin{equation}
|\psi_s\rangle=\sum_{i=1}^M|i\rangle|\phi_{s,i}\rangle,
\qquad a_{s,i}=\|\phi_{s,i}\|,
\qquad \sum_i a_{s,i}^2=1.
\label{eq:LB_query_amplitudes}
\end{equation}
The vector $|\phi_{s,i}\rangle$ includes both the answer register and the rest of the workspace, together with the amplitude associated with address $i$. Its squared norm $a_{s,i}^2$ is therefore the probability of that address.

For a component addressing $i$, the two oracles act identically if $s_i=t_i$. At a differing position, the operator norm of the difference of two unitaries is at most two. Thus the change in the overlap of a related pair is bounded by
\begin{equation}
\left|
\langle O_s\psi_s|O_t\psi_t\rangle
-\langle\psi_s|\psi_t\rangle
\right|
\le2\sum_{i:s_i\ne t_i}a_{s,i}a_{t,i}.
\label{eq:LB_pair_query_change}
\end{equation}
To sum this estimate over the relation, apply the weighted arithmetic--geometric mean inequality at each differing position:
\begin{equation}
2a_{s,i}a_{t,i}
\le
\sqrt{\frac{\ell_{t,i}}{\ell_{s,i}}}\,a_{s,i}^2
+\sqrt{\frac{\ell_{s,i}}{\ell_{t,i}}}\,a_{t,i}^2.
\label{eq:LB_weighted_bound}
\end{equation}
For fixed $s,i$ with $\ell_{s,i}>0$, the definition of $\ell_{\max}$ implies $\ell_{t,i}\le\ell_{\max}/\ell_{s,i}$ for every relevant neighbour $t$. There are exactly $\ell_{s,i}$ such neighbours, so
\begin{equation}
\sum_{\substack{t:(s,t)\in\mathcal R\\s_i\ne t_i}}
\sqrt{\frac{\ell_{t,i}}{\ell_{s,i}}}
\le\ell_{s,i}\frac{\sqrt{\ell_{\max}}}{\ell_{s,i}}
=\sqrt{\ell_{\max}}.
\label{eq:LB_coefficient_sum}
\end{equation}
The same argument bounds the coefficient sum for fixed $t,i$. Summing Eq.~\eqref{eq:LB_weighted_bound} over all related pairs and differing positions, and using the normalization in Eq.~\eqref{eq:LB_query_amplitudes}, therefore gives
\begin{equation}
|W_{q+1}-W_q|
\le\frac{\sqrt{\ell_{\max}}}{S}
\sum_{s\in X\cup Y}\sum_i a_{s,i}^2
=2\sqrt{\ell_{\max}}.
\label{eq:LB_progress_step}
\end{equation}
There is no division by zero in this argument: positions with no differing neighbours contribute nothing. Finally, summing the per-query changes gives
\begin{equation}
(1-c_0)D_{\mathcal R}
\le W_0-W_Q
\le\sum_{q=0}^{Q-1}|W_{q+1}-W_q|
\le2Q\sqrt{\ell_{\max}}.
\end{equation}
Rearranging proves
\begin{equation}
Q\ge\frac{(1-c_0)D_{\mathcal R}}{2\sqrt{\ell_{\max}}}
=\Omega\!\left(\sqrt{\frac{D_{\mathcal R}^2}{\ell_{\max}}}\right).
\label{eq:LB_regular_adversary}
\end{equation}
This proves the regular case of Theorem~\ref{thm:lb-ambainis} needed here and explains why the local multiplicity product controls the power of a quantum query.

We now connect this query bound to equilibrium computation. As in the main text, the row player minimizes the payoff and the column player maximizes it. For a payoff matrix $A$, the minimax value is
\begin{equation}
v(A)=\min_{x\in\Delta^n}\max_j(A^\top x)_j
=\max_{y\in\Delta^m}\min_i(Ay)_i.
\label{eq:LB_value}
\end{equation}
Consequently, for every pair $(x,y)$,
\begin{equation}
\max_j(A^\top x)_j\ge v(A),
\qquad \min_i(Ay)_i\le v(A).
\label{eq:LB_value_sides}
\end{equation}
The first inequality holds because a particular row strategy cannot improve on the minimum over all row strategies; the second follows in the same way from the maximum over column strategies. The gap can therefore be written as a sum of two nonnegative terms:
\begin{equation}
\begin{aligned}
\Gap(x,y)
={}&\bigl[\max_j(A^\top x)_j-v(A)\bigr]\\
&+\bigl[v(A)-\min_i(Ay)_i\bigr].
\end{aligned}
\label{eq:LB_gap_decomposition}
\end{equation}
In particular,
\begin{equation}
\Gap(x,y)\le\eps
\quad\Longrightarrow\quad
\min_i(Ay)_i\ge v(A)-\eps.
\label{eq:LB_column_security}
\end{equation}
Thus the column part of any acceptable output must guarantee almost the game value against every row. We will use only this consequence of equilibrium computation.

We next construct games for which the security guarantee in Eq.~\eqref{eq:LB_column_security} reveals a hidden decision bit. Assume first that $m\ge n\ge2$ and $m\ge4$, with $0<\eps\le1/8$, and define
\begin{equation}
\begin{gathered}
\tau=\min\{n,m/2,1/(4\eps)\},\qquad
N=2\lfloor\tau/2\rfloor,\\
K=2\left\lfloor\frac{m}{2N}\right\rfloor,
\qquad w=N/2,\qquad L=K/2.
\end{gathered}
\label{eq:LB_parameters}
\end{equation}
Here $N$ is the length of each sign string and the number of original rows, $K$ is the number of blocks, and $L$ is the number of blocks in each half. Both $N$ and $K$ are even and at least two. Indeed, $\tau\ge2$, and $N\le m/2$ ensures that at least two blocks fit.

We record the rounding bounds explicitly. Set $r_{\min}=\min\{n,m,1/\eps\}$. Since $\tau\ge r_{\min}/4$ and $2\lfloor\tau/2\rfloor\ge\tau/2$ for $\tau\ge2$, and since $\lfloor u\rfloor\ge u/2$ for $u\ge1$, we have
\begin{equation}
N\ge\frac{r_{\min}}8,
\qquad \frac{m}{2N}\le K\le\frac mN.
\label{eq:LB_rounding}
\end{equation}
The two rounding operations ensure that there are equally many blocks in the two halves and equally many positive and negative signs in every ordinary block. The restriction $N\le1/(4\eps)$ ensures that the marked block's advantage is large enough to be detected despite the permitted equilibrium error.

For a sign string $a=(a_0,\ldots,a_{N-1})\in\{\pm1\}^N$, define a reverse-circulant block with matrix indices starting at one by
\begin{equation}
B(a)_{ij}=a_{(i+j-2)\bmod N},
\qquad 1\le i,j\le N,
\label{eq:LB_circulant}
\end{equation}
and its mean $\mu(a)=N^{-1}\sum_{r=0}^{N-1}a_r$. Every row and every column is a permutation of the string $a$. With $u_N=(1/N,\ldots,1/N)^\top$ and $\mathbf1_N$ the all-ones vector,
\begin{equation}
B(a)u_N=\mu(a)\mathbf1_N,
\qquad u_N^\top B(a)=\mu(a)\mathbf1_N^\top.
\label{eq:LB_uniform_block}
\end{equation}
Uniform row play holds the payoff to $\mu(a)$ against every column, and uniform column play guarantees $\mu(a)$ against every row. These two guarantees show that the block has value exactly $\mu(a)$.

Choose $K$ strings $a^{(1)},\ldots,a^{(K)}$ and concatenate their blocks:
\begin{equation}
A_0=\bigl[B(a^{(1)})\mid\cdots\mid B(a^{(K)})\bigr]
\in\{\pm1\}^{N\times KN}.
\label{eq:LB_concatenation}
\end{equation}
Write $\mu_k=\mu(a^{(k)})$. Uniform play over the $N$ rows gives payoff $\mu_k$ against each column in block $k$, hence at most $\max_k\mu_k$ against any column strategy. Conversely, uniform column play inside a block with largest mean guarantees $\max_k\mu_k$ against every row. Therefore
\begin{equation}
v(A_0)=\max_{1\le k\le K}\mu_k.
\label{eq:LB_block_value}
\end{equation}
The common uniform row strategy is essential: it controls all the blocks simultaneously.

To obtain exactly $n$ rows and $m$ columns, add columns equal to $-1$, and add rows equal to $+1$ on the original columns and $-1$ on the added columns. Every added column is weakly dominated for the maximizing player by an original column, and every added row is weakly dominated for the minimizing player by an original row. More directly, uniform play on the original rows still bounds the payoff above by $\max_k\mu_k$, since added columns pay $-1$; uniform play in a best block still guarantees $\max_k\mu_k$, since added rows pay $+1$. The padded matrix $A\in\{\pm1\}^{n\times m}$ thus has the same value as $A_0$.

We promise that exactly one string, with index $k_*$, has $w+1$ positive signs; each other string has $w$ positive signs. Because $N=2w$, the block means are
\begin{equation}
\mu_k=
\begin{cases}
\gamma:=2/N,&k=k_*,\\
0,&k\ne k_*.
\end{cases}
\qquad v(A)=\gamma\ge8\eps.
\label{eq:LB_marked_value}
\end{equation}
The factor two comes from changing a sign from $-1$ to $+1$, which raises the sum of a string by two. All unknown information lies in the $KN$ signs; the padding is fixed and known. For example, the choice $N=4$, $K=4$ gives ordinary strings with two positive signs and a marked string with three. Their respective means are zero and $1/2$.

To see what an approximate equilibrium reveals about these strings, let $C_k$ be the set of the $N$ original columns in block $k$. For a returned column strategy $y$, define
\begin{equation}
q_k=\sum_{j\in C_k}y_j,
\qquad q_{\rm pad}=1-\sum_{k=1}^Kq_k,
\qquad q_*=q_{k_*}.
\label{eq:LB_block_masses}
\end{equation}
If $(x,y)$ has gap at most $\eps$, Eq.~\eqref{eq:LB_column_security} and the game value in Eq.~\eqref{eq:LB_marked_value} imply
\begin{equation}
\min_i(Ay)_i\ge\gamma-\eps.
\label{eq:LB_row_guarantee}
\end{equation}
On the other hand, averaging the payoffs over the $N$ original rows and using the column averages in Eq.~\eqref{eq:LB_uniform_block} gives
\begin{equation}
\frac1N\sum_{i=1}^{N}(Ay)_i
=\sum_{k=1}^K\mu_kq_k-q_{\rm pad}
=\gamma q_*-q_{\rm pad}
\le\gamma q_*.
\label{eq:LB_average_payoff}
\end{equation}
Every term in this average is at least $\gamma-\eps$ by Eq.~\eqref{eq:LB_row_guarantee}. Combining the two bounds and dividing by $\gamma>0$ yields
\begin{equation}
\gamma-\eps\le\gamma q_*,
\qquad
q_*\ge1-\frac{\eps}{\gamma}\ge\frac78.
\label{eq:LB_mass_concentration}
\end{equation}
This is the link between equilibrium approximation and the hidden input: placing appreciable mass outside the marked block would lose more than the permitted $\eps$ in guaranteed payoff.

Split the blocks into the left half $1,\ldots,L$ and the right half $L+1,\ldots,K$. Given the classical output $y$, calculate
\begin{equation}
q_{\rm left}=\sum_{k=1}^{L}q_k,
\qquad q_{\rm right}=\sum_{k=L+1}^{K}q_k,
\label{eq:LB_half_masses}
\end{equation}
and return the half with larger mass. Whenever the equilibrium algorithm succeeds, the marked half has mass at least $7/8$ and the other half has mass at most $1/8$. The decision is therefore correct on every successful equilibrium output. An equilibrium algorithm with success probability at least $2/3$ consequently decides the marked half with probability at least $2/3$ on every promised input, using no additional oracle calls for this classical postprocessing.

We must also compare the two oracle models. For an original row $1\le i\le N$ and a column $j=(k-1)N+c$ of block $k$, with $1\le c\le N$, the matrix entry is
\begin{equation}
A_{ij}=a^{(k)}_{(i+c-2)\bmod N}.
\label{eq:LB_query_address}
\end{equation}
Its sign address is computable reversibly from $(i,j)$. For padding or invalid matrix addresses, the reversible address calculation can use any fixed sign address, while the matrix answer is computed from the known padding or left unchanged for an invalid address. Query the sign into an ancilla, XOR the required entry encoding into the answer register when the address is valid, and uncompute the sign and address. This simulates the full unitary in Eq.~\eqref{eq:ME_entry_oracle}, including its inverse, with two sign queries on any superposition of addresses. Hence an algorithm using $T$ matrix-entry queries would solve the marked-half problem with $O(T)$ sign queries. Repetition of each sign across a reverse-circulant block does not provide a stronger oracle than this simulation permits.

It remains to lower-bound the sign queries needed to decide the marked half. The input is the concatenated string $s=(a^{(1)},\ldots,a^{(K)})$ of length $M=KN$, restricted to the promise above. Define $f(s)=0$ if the marked block is on the left and $f(s)=1$ if it is on the right, and let $X=f^{-1}(0)$ and $Y=f^{-1}(1)$. We relate $s\in X$ to $t\in Y$ when $t$ is obtained by changing one positive sign in the marked left block to negative and one negative sign in an ordinary right block to positive, with all other signs unchanged. The old marked block becomes ordinary and the chosen right block becomes marked, so the promise is preserved and the required answer changes.

For fixed $s\in X$, there are $w+1$ choices for the removed positive sign, $L$ choices for the right block, and $w$ choices for its negative sign. Different choices give different neighbours. Reversing the procedure gives the same count for a fixed $t\in Y$. Thus
\begin{equation}
d_X=d_Y=D_{\mathcal R}:=Lw(w+1).
\label{eq:LB_degree}
\end{equation}

Fix a related pair $(s,t)$, and consider first the position $i$ of the removed left sign. Starting from $s$, fixing this removal leaves $Lw$ possibilities for the added sign, so $\ell_{s,i}=Lw$. Starting from $t$, fixing the restoration of that same left sign fixes both its block and its position. The remaining choice is which of the $w+1$ positive signs to remove from the marked right block, so $\ell_{t,i}=w+1$.

At the other differing position, in the right block, fixing the addition leaves $w+1$ possible removals from the marked left block. Conversely, fixing the removal from the marked right block leaves $Lw$ possible additions on the left. The two cases are therefore
\begin{equation}
(\ell_{s,i},\ell_{t,i})=
\begin{cases}
(Lw,w+1),&\text{removed left sign},\\
(w+1,Lw),&\text{added right sign}.
\end{cases}
\label{eq:LB_multiplicities}
\end{equation}
These are the only positions where related inputs differ. The two multiplicities exchange roles between the two cases, and their products coincide. This is precisely why the local product in Theorem~\ref{thm:lb-ambainis} is useful. We obtain
\begin{equation}
\ell_{\max}=Lw(w+1)=D_{\mathcal R}.
\label{eq:LB_product_value}
\end{equation}
Applying Theorem~\ref{thm:lb-ambainis} with Eqs.~\eqref{eq:LB_degree} and~\eqref{eq:LB_product_value}, the marked-half problem requires
\begin{equation}
\begin{aligned}
Q_{\rm sign}
&=\Omega\!\left(\sqrt{\frac{D_{\mathcal R}^2}{D_{\mathcal R}}}\right)
=\Omega\!\left(\sqrt{Lw(w+1)}\right)\\
&=\Omega(N\sqrt K).
\end{aligned}
\label{eq:LB_sign_lower_bound}
\end{equation}
The final equality uses $L=K/2$ and $w=N/2$, so $Lw(w+1)=\Theta(KN^2)$. By the oracle simulation above, the same asymptotic lower bound holds for the matrix-entry queries of any successful equilibrium algorithm.

We finally express this bound in terms of the dimensions $n,m$ and duality-gap tolerance $\eps$ appearing in Theorem~\ref{thm:lb}. The rounding estimates in Eq.~\eqref{eq:LB_rounding} give
\begin{equation}
\begin{aligned}
D_{\mathcal R}
&=\frac K2\frac N2\left(\frac N2+1\right)
\ge\frac{KN^2}{8}
\ge\frac{mN}{16}\\
&\ge\frac{m\min\{n,m,1/\eps\}}{128}.
\end{aligned}
\label{eq:LB_dimension_bound}
\end{equation}
Together with the reduction, this proves the required $\Omega(\sqrt{m\min\{n,m,1/\eps\}})$ bound when $m\ge n$ and $m\ge4$. The dependence on the duality-gap tolerance $\eps$ arises from $N\le1/(4\eps)$: the advantage $2/N$ must exceed the permitted equilibrium error by a constant factor. The number of rows limits how large a reverse-circulant block can be, explaining the minimum with the smaller dimension.

If $n>m$, apply the construction to the game with payoff matrix $-A^\top$, whose column dimension is the larger one. The minus sign exchanges the minimizing and maximizing roles consistently. In fact, for all strategy pairs,
\begin{equation}
\begin{aligned}
\Gap_{-A^\top}(y,x)
&=\max_i[-Ay]_i-\min_j[-A^\top x]_j\\
&=\max_j(A^\top x)_j-\min_i(Ay)_i\\
&=\Gap_A(x,y).
\end{aligned}
\label{eq:LB_transpose_gap}
\end{equation}
Swapping the row and column addresses and negating the returned entry simulates the two oracle models with constant overhead. The bound therefore becomes
\begin{equation}
\Omega\!\left(\sqrt{\max(n,m)\min\{n,m,1/\eps\}}\right).
\label{eq:LB_final}
\end{equation}

Finally, if $\max(n,m)<4$, the expression in Eq.~\eqref{eq:LB_final} is bounded by a constant. To show that at least one query is necessary, consider two games with identical rows, with the unique $+1$ column at position one in the first game and at position two in the second, and all other entries $-1$. In either game $v=1$ and $\Gap(x,y)=2(1-y_j)$ for its winning column $j$. An acceptable output thus needs $y_j\ge1-\eps/2>1/2$, so the two acceptable output sets are disjoint. A zero-query algorithm has the same output distribution on both games and cannot assign probability at least $2/3$ to each of these disjoint sets. This proves the remaining constant lower bound and completes the proof of Theorem~\ref{thm:lb}. \qed

\section{Finite-precision implementation}\label{sm:finite}

We now explain how to implement the hybrid algorithm with finitely many bits while preserving the guarantees of Theorems~\ref{thm:B} and~\ref{thm:Bwrap}. The analysis in Sec.~\ref{sm:convergence} is written using exact entropy updates and exact samples from the classical correction distributions. A numerical implementation must also control the rounding of matrix entries, the accuracy of each proximal update, and the finite random bits used for sampling. We bound these contributions explicitly and show that they fit within the accuracy margin already available in Eq.~\eqref{eq:T1_final_gap}. Throughout this section, $d=n+m$, and $\alpha,K,T_{\mathrm{in}},\eta,\delta,\rho$ denote the parameters of Theorem~\ref{thm:B}.

We first specify the role of the entry encoding in Eq.~\eqref{eq:ME_entry_oracle}. If the input matrix consists of exactly represented finite-bit entries, the encoding introduces no additional error. If instead it represents a real matrix $A$ through a rounded matrix $\widetilde A$, choose the entry precision so that
\begin{equation}
\max_{i,j}|A_{ij}-\widetilde A_{ij}|
\le\kappa:=\frac{\eps}{4096},
\qquad |\widetilde A_{ij}|\le1.
\label{eq:F_entry_precision}
\end{equation}
The algorithm is then analyzed on the matrix $\widetilde A$ actually supplied by the oracle. For every pair of strategies, each coordinate of $(A-\widetilde A)y$ and $(A-\widetilde A)^\top x$ has magnitude at most $\kappa$. Since the maximum and minimum of a vector change by at most its largest coordinate perturbation,
\begin{equation}
|\Gap_A(x,y)-\Gap_{\widetilde A}(x,y)|
\le2\kappa.
\label{eq:F_entry_gap}
\end{equation}
It therefore suffices to prove the finite-arithmetic guarantee for the encoded matrix and add $2\kappa$ at the end. To simplify notation, the symbol $A$ in the intervening analysis denotes this encoded matrix. The required entry precision is an assumption on the supplied oracle; it does not require reconstructing or loading the full matrix.

The next issue is that exact entropic updates can produce extremely small positive coordinates. We avoid storing such coordinates by imposing a common probability floor. Choose
\begin{equation}
f=2^{-\lceil\log_2(1024d/\eps)\rceil},
\qquad
\mathcal Z_f=
\{(x,y)\in\Delta^n\times\Delta^m:x_i,y_j\ge f\}.
\label{eq:F_floor}
\end{equation}
Because $f\le\eps/(1024d)<1/d$, both uniform strategies are feasible. All inner and outer minimizations are now performed over the convex set $\mathcal Z_f$. This restriction retains the entropy strong-convexity and three-point inequalities used in Secs.~\ref{sm:inner} and~\ref{sm:convergence}. It also ensures that every stored strategy coordinate $p_i$ satisfies $|\ln p_i|\le\ln(1/f)$.

We must check that solving the restricted problem still gives an approximate equilibrium of the original game. For an arbitrary comparator $u=(u^x,u^y)\in\mathcal Z$, define
\begin{equation}
u^{x,f}=(1-nf)u^x+f\mathbf1_n,
\qquad
u^{y,f}=(1-mf)u^y+f\mathbf1_m.
\label{eq:F_floored_comparator}
\end{equation}
Both blocks have unit mass and coordinates at least $f$, so $u^f\in\mathcal Z_f$. Moreover,
\begin{equation}
\begin{aligned}
\|u^{x,f}-u^x\|_1
&=f\|\mathbf1_n-nu^x\|_1\le2nf,\\
\|u^{y,f}-u^y\|_1
&=f\|\mathbf1_m-mu^y\|_1\le2mf.
\end{aligned}
\end{equation}
Define the restricted gap by
\begin{equation}
\Gap_f(z)=\sup_{u\in\mathcal Z_f}\langle g(z),z-u\rangle.
\end{equation}
Every coordinate of $g(z)$ has magnitude at most one. Thus, for every unrestricted comparator $u$,
\begin{equation}
\begin{aligned}
\langle g(z),z-u\rangle
&=\langle g(z),z-u^f\rangle
+\langle g(z),u^f-u\rangle\\
&\le\Gap_f(z)+2df.
\end{aligned}
\end{equation}
Taking the supremum over $u\in\mathcal Z$, and using $\mathcal Z_f\subseteq\mathcal Z$ for the opposite inequality, gives
\begin{equation}
0\le\Gap(z)-\Gap_f(z)
\le2df\le\frac{\eps}{512}.
\label{eq:F_floor_gap}
\end{equation}
The cost of the floor is therefore additive and independent of the number of iterations. The uniform initial anchor continues to satisfy $V_{a_0}(u)\le D=\ln(nm)$ for all feasible comparators.

We next describe how to compute the floored updates. On either simplex block, an inner or outer update minimizes an objective of the form
\begin{equation}
F(p)=\langle v-\ell,p\rangle
+\lambda\sum_{i=1}^s p_i\ln p_i,
\qquad
p\in\Delta_f^s:=\{p\in\Delta^s:p_i\ge f\},
\label{eq:F_objective}
\end{equation}
where $s$ is the size of that block and $\lambda>0$. For the inner update in Eq.~\eqref{eq:main_inner_update}, its coefficients are
\begin{equation}
\begin{aligned}
\lambda&=\frac\alpha2+\frac1\eta,\\
\ell&=\frac\alpha2\ln a+\frac1\eta\ln w_{t-1},\\
v&=\widehat g_a+\Delta_{t-1},
\end{aligned}
\label{eq:F_inner_coefficients}
\end{equation}
with logarithms and vectors restricted to the block under consideration. For the outer update in Eq.~\eqref{eq:main_outer_update},
\begin{equation}
\lambda=2\alpha,
\qquad \ell=2\alpha\ln a,
\qquad v=\widetilde g.
\label{eq:F_outer_coefficients}
\end{equation}
These identities follow by expanding each Kullback--Leibler divergence and discarding terms independent of $p$.

Since the entropy is strictly convex, $F$ has a unique minimizer $p^*$. Introduce a multiplier $\theta$ for the constraint $\sum_i p_i=1$ and nonnegative multipliers $\beta_i$ for $p_i\ge f$. The stationarity and complementary-slackness conditions are
\begin{equation}
\begin{aligned}
v_i-\ell_i+\lambda(1+\ln p_i^*)+\theta-\beta_i&=0,\\
\beta_i\ge0,\qquad p_i^*\ge f,
\qquad \beta_i(p_i^*-f)&=0.
\end{aligned}
\label{eq:F_KKT}
\end{equation}
If $p_i^*>f$, then $\beta_i=0$ and the coordinate is proportional to $\exp((\ell_i-v_i)/\lambda)$. If that unconstrained value is below $f$, the floor is active. Consequently,
\begin{equation}
p_i^*=\max\{f,c\,e^{(\ell_i-v_i)/\lambda}\},
\qquad
\sum_{i=1}^s\max\{f,c\,e^{(\ell_i-v_i)/\lambda}\}=1.
\label{eq:F_waterfill}
\end{equation}
This is the floored version of the multiplicative-weights update. Its normalization is a one-dimensional monotone equation.

For numerical stability, write $r_i=(\ell_i-v_i)/\lambda$, $r_{\max}=\max_i r_i$, and $b=\ln c$. The normalizing function
\begin{equation}
\Phi(b)=\sum_i\max\{f,e^{b+r_i}\}
\end{equation}
is continuous, and its root $\Phi(b)=1$ lies in
\begin{equation}
-r_{\max}-\ln s\le b\le-r_{\max}.
\label{eq:F_normalization_bracket}
\end{equation}
Indeed, at the lower endpoint every summand is at most $1/s$, whereas at the upper endpoint at least one summand is one. Since $sf<1$, at least one coordinate is above the floor at the root, making the normalization unique. Bisection on this interval computes it without evaluating large positive exponents. Any coordinate certified to satisfy $b+r_i\le\ln f$ can be set directly to $f$. A block of size one is simply the fixed distribution $(1)$.

To quantify numerical accuracy, it is useful to control the first-order optimality condition rather than only the objective value. For a feasible vector $p$, define
\begin{equation}
\operatorname{Res}_F(p)
=\sup_{u\in\Delta_f^s}\langle\nabla F(p),p-u\rangle.
\label{eq:F_residual}
\end{equation}
The residual is nonnegative because $u=p$ is feasible, and it vanishes at the exact minimizer. It can also be checked directly. Writing $q=\nabla F(p)$, the minimum of $\langle q,u\rangle$ over $\Delta_f^s$ is obtained by placing the remaining mass $1-sf$ on a coordinate where $q_i$ is smallest. Hence
\begin{equation}
\operatorname{Res}_F(p)
=\langle q,p\rangle-f\sum_iq_i-(1-sf)\min_iq_i.
\label{eq:F_residual_certificate}
\end{equation}
Certified bounds on logarithms therefore give a computable upper bound on the residual.

We now relate this condition to the precision used to compute $p$. Suppose $\|p-p^*\|_1\le\xi$. Quantum estimates are clipped to $[-2,2]$, and each coordinate of the centered correction has magnitude at most two. Thus $\|v\|_\infty\le4$ for the inner updates and at most two for the outer updates. In either case, $\|\ell\|_\infty\le\lambda\ln(1/f)$. Using $p_i,p_i^*\ge f$, we obtain
\begin{equation}
\begin{aligned}
\|\nabla F(p^*)\|_\infty
&\le4+\lambda\bigl(1+2\ln(1/f)\bigr),\\
\|\nabla F(p)-\nabla F(p^*)\|_\infty
&\le\frac\lambda f\|p-p^*\|_1.
\end{aligned}
\label{eq:F_gradient_bounds}
\end{equation}
The second inequality follows from the mean-value bound $|\ln p_i-\ln p_i^*|\le|p_i-p_i^*|/f$. Optimality of $p^*$ gives $\langle\nabla F(p^*),p^*-u\rangle\le0$, and the diameter of a simplex in the $\ell_1$ norm is at most two. Therefore,
\begin{equation}
\begin{aligned}
\langle\nabla F(p),p-u\rangle
\le{}&\langle\nabla F(p^*),p-p^*\rangle\\
&+\langle\nabla F(p)-\nabla F(p^*),p-u\rangle\\
\le{}&C_\lambda\xi,\\
C_\lambda={}&4+\lambda\bigl(1+2\ln(1/f)\bigr)+\frac{2\lambda}{f}.
\end{aligned}
\label{eq:F_coordinate_residual}
\end{equation}
This gives a sufficient coordinate tolerance for each update.

Set
\begin{equation}
\nu=\frac{\eps}{4096}
\label{eq:F_update_tolerance}
\end{equation}
and require the sum of the residuals of the two simplex blocks to be at most $\nu$. For each block, approximate the minimizer to within $\xi\le\nu/(4C_\lambda)$ in $\ell_1$ distance. This leaves room to certify the residual with interval arithmetic. In the bisection for Eq.~\eqref{eq:F_waterfill}, write $p_i(b)=\max\{f,e^{b+r_i}\}$. By coordinatewise monotonicity, $\|p(b)-p^*\|_1=|\Phi(b)-1|$. In bisection, evaluate $\Phi(b)$ with an interval of width at most $\xi/(16s)$. If this interval contains one, all coordinates of the trial vector differ from $p^*$ by at most $\xi/(16s)$. Otherwise the interval determines the bisection direction. Once the bracket is sufficiently small, monotonicity and the bounded derivatives of the active exponentials give the same coordinate tolerance. Set $t=\xi/(16s)$ and enclose $p_i(b)$ in an interval $[l_i,u_i]$ of width at most $t$. Since $|p_i(b)-p_i^*|\le t$, taking $\underline p_i=\max\{f,l_i-t\}$ gives $0\le p_i^*-\underline p_i\le3t<\xi/(4s)$.

Choose a dyadic grid of spacing $h=2^{-B_p}$ containing the floor $f$. Round the lower endpoints down to that grid. The resulting vector has sum at most one and still satisfies the floor, and the deficit is an integer multiple of $h$. Add the whole deficit to one coordinate to enforce normalization. Taking
\begin{equation}
2^{-B_p}\le\frac{\xi}{4s}
\label{eq:F_coordinate_bits}
\end{equation}
ensures a deficit of at most $s(\xi/(4s)+h)\le\xi/2$, so the completed vector is within $\xi$ of $p^*$ in $\ell_1$ distance. Its exact residual is at most $\nu/4$ per block. Certified evaluation of Eq.~\eqref{eq:F_residual_certificate} to sufficient precision then verifies the total residual bound $\nu$.

We next propagate these residuals through the convergence proof. Let $z$ denote an implemented outer update from anchor $a$, using the vector $\widetilde g$. Its residual guarantee means
\begin{equation}
\langle\widetilde g+2\alpha\nabla V_a(z),z-u\rangle
\le\nu,
\qquad u\in\mathcal Z_f.
\end{equation}
Rearranging with the Bregman three-point identity gives
\begin{equation}
\langle\widetilde g,z-u\rangle
\le2\alpha\bigl[V_a(u)-V_z(u)-V_a(z)\bigr]+\nu.
\label{eq:F_approx_three_point}
\end{equation}
Thus the exact outer inequality \eqref{eq:T1_three_point} acquires an additive error of at most $\nu$ per epoch.

For the inner loop, the same residual condition adds at most $\nu$ to the composite mirror-descent inequality at each iteration. In the proof of Lemma~\ref{lem:inner}, Eq.~\eqref{eq:L2_first_regret} consequently acquires at most $T_{\mathrm{in}}\nu$. After division by $T_{\mathrm{in}}$, all subsequent inequalities acquire only $\nu$. In particular, for the implemented averaged midpoint $w$,
\begin{equation}
\begin{aligned}
&\mathbb E\!\left[
\sup_{u\in\mathcal Z_f}
\{\langle g(w)+e,w-u\rangle-\alpha V_a(u)\}
\,\middle|\,a,e\right]\\
&\qquad\le-\frac\alpha8
\mathbb E[\|w-a\|^2\mid a,e]+\nu.
\end{aligned}
\label{eq:F_approx_inner}
\end{equation}
The ghost sequence remains an exact analytical construction. The implemented iterates are still determined before the next classical correction is sampled, so its martingale argument remains valid. The coefficient of the negative movement term is unchanged, and the cancellation in Eq.~\eqref{eq:T1_cancellation} is preserved.

There is one further numerical effect because the outer update is paired with its own quantum estimation error. Write $\widetilde g=g(w)+h$, let $z^*$ be the exact floored minimizer for this noisy vector, and let $\widehat z$ be the exact floored minimizer for $g(w)$. The implemented point is $z$. If $F$ denotes the sum of the two outer block objectives, its gradient is $2\alpha$-strongly monotone in the product norm used in Sec.~\ref{sm:convergence}. Taking $u=z^*$ in the residual inequality and using exact optimality at $z^*$ gives
\begin{equation}
\begin{aligned}
2\alpha\|z-z^*\|^2
&\le\langle\nabla F(z)-\nabla F(z^*),z-z^*\rangle\\
&\le\langle\nabla F(z),z-z^*\rangle
\le\nu.
\end{aligned}
\label{eq:F_residual_distance}
\end{equation}
Hence $\|z-z^*\|\le\sqrt{\nu/(2\alpha)}$. The same optimality argument for the exact noisy and noiseless minimizers gives the stability estimate
\begin{equation}
\|z^*-\widehat z\|\le\frac{\|h\|_*}{2\alpha},
\label{eq:F_exact_stability}
\end{equation}
which is Eq.~\eqref{eq:T1_prox_stability} on the restricted domain. In the auxiliary process, $\|h\|_*\le\sqrt2\delta$. Splitting $z-\widehat z=(z-z^*)+(z^*-\widehat z)$ therefore yields
\begin{equation}
\begin{aligned}
-\langle h,z\rangle
&\le-\langle h,\widehat z\rangle
+\|h\|_*\bigl(\|z-z^*\|+\|z^*-\widehat z\|\bigr)\\
&\le-\langle h,\widehat z\rangle
+\frac{\delta^2}{\alpha}
+\delta\sqrt{\frac\nu\alpha}.
\end{aligned}
\label{eq:F_approx_stability}
\end{equation}
The term $\delta^2/\alpha$ is already present in the exact-arithmetic proof. The additional contribution is only $\delta\sqrt{\nu/\alpha}$.

Combining Eqs.~\eqref{eq:F_approx_three_point}, \eqref{eq:F_approx_inner}, and~\eqref{eq:F_approx_stability}, the total extra proximal error after averaging over epochs is at most
\begin{equation}
E_{\mathrm{prox}}
\le2\nu+\delta\sqrt{\frac\nu\alpha}
=\frac{2\eps}{4096}+\frac{\eps}{1024}.
\label{eq:F_prox_budget}
\end{equation}
The two copies of $\nu$ come respectively from the inner-loop guarantee and the outer first-order condition. The last equality uses $\delta=\sqrt{\eps\alpha}/16$ and $\nu=\eps/4096$. Entropy telescoping and the conditional-bias and martingale bounds are otherwise unchanged. In particular, the errors do not accumulate as $KT_{\mathrm{in}}\nu$: the inner and outer averaging remove these iteration factors.

It remains to implement the classical sampling used in Eq.~\eqref{eq:L2_correction}. Each correction draws one index proportionally to $|w^x-a^x|$ and one proportionally to $|w^y-a^y|$. If the relevant difference is zero, the corresponding correction block is zero and no sample is needed. Otherwise, the stored rational weights determine a rational distribution $(p_1,\ldots,p_s)$. Form its cumulative sums $P_j=\sum_{i\le j}p_i$ and use inverse cumulative sampling. Computing these sums costs $O(s)$ arithmetic operations, within the $O(d)$ cost of reading the sampled row and column.

Exact inverse cumulative sampling uses $U\sim\operatorname{Unif}[0,1)$. A sampler using $B_s$ random bits instead uses
\begin{equation}
U_{B_s}=\frac{\lfloor2^{B_s}U\rfloor}{2^{B_s}},
\qquad
0\le U-U_{B_s}<2^{-B_s}.
\label{eq:F_sampling_coupling}
\end{equation}
The two samplers choose different indices only if one of the $s-1$ internal cumulative boundaries lies between $U_{B_s}$ and $U$. For each boundary this can happen on an interval of length at most $2^{-B_s}$, so the disagreement probability for one draw is at most $s2^{-B_s}$.

One execution uses at most two draws per classical correction and at most $K(T_{\mathrm{in}}-1)$ corrections. Hence the number of draws is at most $H=\max\{1,2K(T_{\mathrm{in}}-1)\}$. Choose
\begin{equation}
B_s\ge\left\lceil\log_2\frac{8192Hd}{\eps}\right\rceil.
\label{eq:F_sampling_bits}
\end{equation}
The distributions are selected adaptively, so we couple the two processes only up to their first differing sample. While their histories agree, they have identical cumulative boundaries and the preceding one-draw estimate holds conditionally on that history. A union bound over these first-disagreement events gives
\begin{equation}
\Pr(\text{any sampling disagreement})
\le Hd2^{-B_s}\le\frac{\eps}{8192}.
\label{eq:F_sampling_failure}
\end{equation}
If no sample differs, the two executions have identical outputs. Otherwise, both duality gaps still lie in $[0,2]$. The resulting change in the expected gap is therefore at most
\begin{equation}
E_{\mathrm{samp}}\le2\Pr(\text{any disagreement})
\le\frac{\eps}{4096}.
\label{eq:F_sampling_gap}
\end{equation}
As in Lemma~\ref{lem:aux}, this transfers a guarantee between coupled processes without conditioning the analysis on their agreement. We first analyze exact classical sampling with finite-accuracy proximal updates and then transfer the expectation to the finite-bit sampler.

We can now collect all errors. Equation~\eqref{eq:T1_auxiliary_gap} bounds the reference auxiliary gap by $15\eps/256<\eps/16$. The quantum-estimator coupling in Lemma~\ref{lem:aux} adds at most $\eps/32$. The floor, proximal residuals, finite-bit sampling, and optional input rounding contribute the amounts in Eqs.~\eqref{eq:F_floor_gap}, \eqref{eq:F_prox_budget}, \eqref{eq:F_sampling_gap}, and~\eqref{eq:F_entry_gap}, respectively. Consequently, for the original target matrix,
\begin{equation}
\begin{aligned}
\mathbb E[\Gap_A(\bar z_{\mathrm{finite}})]
<&\frac{\eps}{16}+\frac{\eps}{32}
+\frac{\eps}{512}
+\frac{2\eps}{4096}+\frac{\eps}{1024}
+\frac{\eps}{4096}+2\kappa\\
\le&\frac{401\eps}{4096}
<\frac{\eps}{8}.
\end{aligned}
\label{eq:F_final_budget}
\end{equation}
For an exactly encoded input, the term $2\kappa$ is absent. Thus the expected-gap guarantee used in Theorem~\ref{thm:B} survives a finite-precision implementation with room to spare.

We finally bound the number of precision bits. From Eq.~\eqref{eq:F_floor}, $1/f<2048d/\eps$. The update coefficients satisfy $\lambda=O(1/\alpha)$, since $\eta=\alpha/20$ and $\alpha\le1$. Therefore $C_\lambda$, $1/\xi$, and the number of sampling draws are polynomial in $d,1/\eps,1/\alpha$, up to logarithms. Equations~\eqref{eq:F_coordinate_bits} and~\eqref{eq:F_sampling_bits} consequently require
\begin{equation}
B_p,B_s
=O\!\left(\log\frac d\eps+\log\frac1\alpha\right)
\label{eq:F_precision_cost}
\end{equation}
bits. With $\alpha=\Theta(\eps^{1/3})$, this is $O(\log(d/\eps))$. Certified bisection and the elementary functions in the update can be evaluated to these tolerances with a number of bit operations polynomial in the precision, giving only polylogarithmic overhead in the parameters of the query bound.

The initial uniform weights can be stored exactly as rationals. Each updated strategy uses a common dyadic grid. The midpoint average has denominator dividing $T_{\mathrm{in}}2^{B_p}$, and the final average has denominator dividing $KT_{\mathrm{in}}2^{B_p}$. These averages and the rational differences used for sampling can therefore be accumulated exactly with an additional $O(\log K+\log T_{\mathrm{in}}+\log d)$ bits. The normalization step is performed before storage, so no later renormalization error is introduced.

The parameters themselves can also be chosen with finite arithmetic. Choose a dyadic $\alpha$ within a factor two of $(\eps/16)^{1/3}$, retain $\eta=\alpha/20$, and set $K=\lceil128\alpha \overline L_B/\eps\rceil$ using a certified upper bound $\overline L_B$ within a constant factor of $L_B$. Choose $T_{\mathrm{in}}=\lceil80/\alpha^2\rceil$ and a dyadic $\delta$ between one half and one times $\sqrt{\eps\alpha}/16$. Finally choose a positive dyadic $\rho$ no larger than either $\delta^2/64$ or $\eps/(128dK)$ and within a constant factor of their minimum. The proof uses only these lower bounds on the iteration counts and upper bounds on the error tolerances, together with $0<\alpha\le1$. Every error estimate above therefore continues to hold, and all iteration counts and query costs change by at most constant factors.

Finite-precision quantum gates and payoff reconstruction are already included in the estimator analysis in Sec.~\ref{sec:proof_ME}. To make its gate-accuracy requirement explicit, let $N_{\mathrm{gates}}$ bound the number of ideal circuit operations used in one scalar estimate before precision-dependent gate synthesis, excluding the supplied entry oracle. If each operation is implemented within operator norm $\rho/(32N_{\mathrm{gates}})$ of its ideal value, telescoping the product of unitaries bounds the final state error by $\rho/32$. The measurement distributions then differ by at most $\rho/16$ in total variation, as allowed in that analysis. This requires $O(\log(N_{\mathrm{gates}}/\rho))$ accuracy bits. Under the coherent-access assumptions stated in Sec.~\ref{sm:convergence}, these are logarithmic precision requirements and preserve the soft-order operation counts as well as the query exponent.

Finally, before adding $2\kappa$, Eq.~\eqref{eq:F_final_budget} gives $\mathbb E[\Gap_{\widetilde A}(\bar z_{\mathrm{finite}})]<399\eps/4096<\eps/8$. Apply Eq.~\eqref{eq:T2_markov} to this encoded gap. With accurate verification on $\widetilde A$, every candidate with encoded gap at most $\eps/2$ passes since $\eps/2+\eps/6=2\eps/3$. Verification uses the stored finite-bit strategies and the estimator of Lemma~\ref{lem:E}. The scalar error and failure tolerances can be rounded down to dyadics within a factor two, taking $\rho_{\mathrm v}$ small enough for the rounded $\delta_{\mathrm v}$ to satisfy Lemma~\ref{lem:E}. If $\eps$ or $\beta$ requires finite encoding, use dyadic tolerances no larger than the requested ones and within a factor two, using the same dyadic $\eps$ in Eq.~\eqref{eq:F_entry_precision}. Conditional on accurate verification estimates, a candidate accepted on the rounded matrix has true gap at most $5\eps/6+2\kappa<\eps$ by Eqs.~\eqref{eq:T2_accepted_gap} and~\eqref{eq:F_entry_gap}. The same success probability $1-\beta$ and the query bound in Eq.~\eqref{eq:T2_final_complexity} follow. This completes the finite-precision justification of both guarantees.

\end{document}